\documentclass[aps,prd,reprint,eqsecnum,amsmath,amssymb,longbibliography,nofootinbib,floatfix,superscriptaddress]{revtex4-2}
\usepackage[T1]{fontenc}
\usepackage{lmodern}
\usepackage{slashed}
\usepackage{hyperref}
\hypersetup{hidelinks,
  pdftitle={Electroweak open quantum systems},
  pdfauthor={Yu Su, Lu Han, and Yao Wang}}
\newcommand{\dd}{\mathrm{d}}
\newcommand{\ii}{\mathrm{i}}
\newcommand{\ee}{\mathrm{e}}
\newcommand{\hc}{\mathrm{H.c.}}
\newcommand{\diag}{\operatorname{diag}}
\newcommand{\ket}[1]{\lvert #1\rangle}
\newcommand{\bra}[1]{\langle #1\rvert}
\newcommand{\vect}[1]{\boldsymbol{#1}}
\newcommand{\HS}{H_{\mathrm S}}
\newcommand{\HE}{H_{\mathrm E}}
\newcommand{\HI}{H_{\mathrm{SE}}}
\newcommand{\Lcal}{\mathcal L}
\newcommand{\Hcal}{\mathcal H}
\newcommand{\sW}{s_{\mathrm W}}
\newcommand{\cW}{c_{\mathrm W}}
\newcommand{\GF}{G_{\mathrm F}}

\begin{document}
\raggedbottom
\title{Electroweak open quantum systems}
\author{Yu Su}
\affiliation{Hefei National Research Center for Physical Sciences at the Microscale, University of Science and Technology of China, Hefei, Anhui 230026, China}

\author{Lu Han}
\affiliation{Department of Physics, King's College London, London WC2R 2LS, United Kingdom}

\author{Yao Wang}
\email{wy2010@ustc.edu.cn}
\affiliation{Hefei National Research Center for Physical Sciences at the Microscale, University of Science and Technology of China, Hefei, Anhui 230026, China}

\begin{abstract}
This work is intended for researchers in open quantum
systems who are interested in particle physics, aiming to derive the Hamiltonian of an open quantum
system from electroweak theory.
As a preliminary step, we derive the system-environment
Hamiltonian for an atom coupled to the radiation field
from quantum electrodynamics.
We then discuss spontaneous electroweak symmetry breaking
and derive the Hamiltonian for an atom coupled to both
radiation and neutrinos in the low-energy limit.
\end{abstract}
\maketitle

\section{Introduction}
\label{sec:intro}

The dynamics of an open quantum system is usually described
by the reduced density operator obtained by tracing over
the degrees of freedom of the environment~\cite{Breuer2002}.
In the projection operator approach, one derives its
equation of motion from the Liouville equation for the
total system~\cite{Nakajima1958,Zwanzig1960}. In the path
integral approach, the effect of the environment is
described by the influence functional~\cite{Feynman1963}.
In either case, one needs to specify the system--environment
interaction. For an atom, the coupling to the radiation
field has been extensively studied. The weak interaction
with neutrinos, familiar in particle physics, has received
much less attention in this context.

Quantum electrodynamics (QED) describes the interaction of
charged particles with the quantized electromagnetic
field~\cite{Weinberg}. It accounts, in particular, for the
emission and absorption of photons by atoms~\cite{Andrews}.
In the 1960s, the work of Glashow, Weinberg, and Salam led
to the electroweak theory, which unifies the electromagnetic
and weak interactions~\cite{Glashow1961,Weinberg1967,Salam1968}.

In this work, we derive the system--environment Hamiltonian
for an atom coupled to radiation and neutrinos. In
Sec.~\ref{sec:qed}, we first derive the atom--radiation
Hamiltonian from QED in the electric-dipole approximation.
In Sec.~\ref{sec:ew}, we discuss spontaneous electroweak
symmetry breaking and derive the atom--neutrino interaction
in the low-energy limit. 

Throughout we use rationalized units with
$\hbar=c=\epsilon_0=k_{\rm B}=1$ and write $\beta=1/T$.
The electron charge is $-e$, with $e>0$.\footnote{In these units,
the fine-structure constant is $\alpha_{\rm em}=e^2/(4\pi)$.
In the low-energy limit, $\alpha_{\rm em}\simeq 1/137$.}
Spacetime indices $\mu,\nu,\ldots$ run from 0 to 3 and
spatial indices $i,j,\ldots$ from 1 to 3. Repeated
spacetime and spatial indices are summed. We write $x^\mu=(t,\vect x)$ and use
\begin{equation}
 (g_{\mu\nu})=(g^{\mu\nu})=\diag(1,-1,-1,-1).
\end{equation}
It follows that $a_\mu=(a^0,-\vect a)$ for
$a^\mu=(a^0,\vect a)$. The scalar product of two
four-vectors reads
\begin{equation*}
\begin{aligned}
 ab&=a\cdot b=a_\mu b^\mu=a^\mu b_\mu=g^{\mu\nu}a_\mu b_\nu=g_{\mu\nu}a^\mu b^\nu\\
 &=a^0b^0-\vect a\cdot\vect b.
\end{aligned}
\end{equation*}
Bold symbols denote three-vectors, with
$\vect a\cdot\vect b$ being the ordinary Euclidean scalar
product. For a three-vector $\vect E$ we denote its
Cartesian components by $E_i$. With the above metric, the
covariant and contravariant components of the four-gradient
read
\begin{equation*}
 \partial_\mu=\frac{\partial}{\partial x^\mu}=(\partial_0,\nabla),
 \quad
 \partial^\mu=\frac{\partial}{\partial x_\mu}=(\partial_0,-\nabla),
\end{equation*}
where $\partial_0=\partial_t$. Contracting the two, we
obtain the d'Alembert operator
$
 \Box\equiv\partial^2=\partial_\mu\partial^\mu
      =\partial_0^2-\nabla^2
$.

\section{Electrodynamic open quantum systems}
\label{sec:qed}

In this section, as a first step toward extending our framework to electroweak interactions, we present a detailed derivation of the open-system Hamiltonian starting from QED.

\subsection{The QED Hamiltonian}
\label{sec:QEDham}
Let us denote the electromagnetic four-potential by
$A^\mu=(\phi,\vect A)$, with $\phi$ and $\vect A$ being the
scalar and vector potentials, respectively. For each species
$r$ of particles with mass $m_r$ and charge $q_r$, we
introduce the Dirac field $\psi_r$ and its adjoint
$\bar\psi_r=\psi_r^\dagger\gamma^0$. The Dirac matrices
$\gamma^\mu$ satisfy
$
 \{\gamma^\mu,\gamma^\nu\}=2g^{\mu\nu}I_4$, where $I_n$
denotes the $n$-dimensional identity matrix. We use
$[A,B]=AB-BA$ and $\{A,B\}=AB+BA$ for the commutator and
anticommutator, respectively.

For any four-vector $a^\mu$, we adopt the slash notation
$\slashed a\equiv\gamma^\mu a_\mu$.\footnote{In particular,
$\slashed\partial=\gamma^\mu\partial_\mu$,
$\slashed A=\gamma^\mu A_\mu$, and
$\slashed D=\gamma^\mu D_\mu$.} The Lagrangian density of
QED reads~\cite{Weinberg}
\begin{equation}
 \Lcal_{\rm QED}=-\frac14F_{\mu\nu}F^{\mu\nu}
 +\sum_r\bar\psi_r(\ii\slashed D^{(r)}-m_r)\psi_r,
\label{eq:Lqed}
\end{equation}
where
\begin{equation*}
 F_{\mu\nu}=\partial_\mu A_\nu-\partial_\nu A_\mu
\end{equation*}
is the electromagnetic field strength tensor, and
\begin{equation*}
 D_\mu^{(r)}=\partial_\mu+\ii q_r A_\mu
\end{equation*}
is the covariant derivative for particles of species $r$.
The substitution $\partial_\mu\to D_\mu^{(r)}$ is usually
referred to as minimal coupling.

Since $\ii\slashed D^{(r)}=\ii\slashed\partial-q_r\slashed A$,
Eq.~\eqref{eq:Lqed} can be written as
\begin{equation*}
\thinmuskip=2mu\medmuskip=2mu\thickmuskip=3mu
 \Lcal_{\rm QED}=-\frac14F_{\mu\nu}F^{\mu\nu}
 +\sum_r\bar\psi_r(\ii\slashed\partial-m_r)\psi_r
 -\sum_r q_r\bar\psi_r\slashed A\psi_r.
\end{equation*}
The first two terms describe the free electromagnetic and
Dirac fields, respectively. Of interest here is the last
term, which reads
\begin{equation*}
 \Lcal_{\rm int}
 =-\sum_r q_r\bar\psi_r\gamma^\mu\psi_r A_\mu=-j^\mu A_\mu
 =-\rho_c\phi+\vect j\cdot\vect A,
\end{equation*}
where we have introduced the electromagnetic four-current
\begin{equation}
 j^\mu\equiv\sum_r q_r\bar\psi_r\gamma^\mu\psi_r
           =(\rho_c,\vect j).
\label{eq:chargecurrent}
\end{equation}
By noting that $\bar\psi_r=\psi_r^\dagger\gamma^0$ and
$(\gamma^0)^2=I_4$, we obtain the charge and current
densities as
\begin{equation*}
 \rho_c=\sum_r q_r\psi_r^\dagger\psi_r,\qquad
 \vect j=\sum_r q_r\psi_r^\dagger\vect\alpha\psi_r,
\end{equation*}
with $\alpha^i=\gamma^0\gamma^i$. For later use we further
denote $\beta_D=\gamma^0$.

Let us first collect the terms involving time derivatives in
Eq.~\eqref{eq:Lqed}. For the electromagnetic field, we have
\begin{equation}
 \vect E=-\dot{\vect A}-\nabla\phi,\qquad
 \vect B_{\rm em}=\nabla\times\vect A,
\label{eq:EBdef}
\end{equation}
where the dot denotes a time derivative. By noting that
$A_\mu=(\phi,-\vect A)$ and taking $\epsilon^{123}=1$, we
have, for the components of $F_{\mu\nu}$,
\begin{equation*}
 F_{0i}=E_i,\qquad
 F_{ij}=-\epsilon^{ijk}B_{{\rm em},k}.
\end{equation*}
Using $F^{0i}=-F_{0i}$ and $F^{ij}=F_{ij}$, we have
\begin{equation*}
 F_{\mu\nu}F^{\mu\nu}
=2F_{0i}F^{0i}+F_{ij}F^{ij}=-2\vect E^{\,2}+2\vect B_{\rm em}^{\,2}.
\end{equation*}
On the other hand, for the Dirac fields we have
\begin{equation*}
\begin{aligned}
\bar\psi_r(\ii\slashed\partial-m_r)\psi_r&=\psi_r^\dagger\gamma^0
 (\ii\gamma^0\partial_t+\ii\gamma^i\partial_i-m_r)\psi_r\\
 &=\ii\psi_r^\dagger\dot\psi_r
 -\psi_r^\dagger(-\ii\vect\alpha\cdot\nabla+\beta_Dm_r)\psi_r.
\end{aligned}
\end{equation*}
Substituting the above expressions into Eq.~\eqref{eq:Lqed},
we obtain
\begin{equation}
\begin{aligned}
 \Lcal_{\rm QED}={}&
 \frac12(\dot{\vect A}+\nabla\phi)^2
 -\frac12\vect B_{\rm em}^{\,2}+\sum_r\ii\psi_r^\dagger\dot\psi_r-\rho_c\phi\\
 &-\sum_r\psi_r^\dagger
 \big[\vect\alpha\cdot(-\ii\nabla-q_r\vect A)
 +\beta_Dm_r\big]\psi_r.
\end{aligned}
\label{eq:Lqedcomponents}
\end{equation}

Note that Eq.~\eqref{eq:Lqedcomponents} involves
$\nabla\phi$ but no $\dot\phi$. The momentum conjugate to
$\phi$ thus vanishes. Variation with respect to $\phi$ gives
\begin{equation*}
 \frac{\partial\Lcal_{\rm QED}}{\partial\phi}
 -\nabla\cdot
 \frac{\partial\Lcal_{\rm QED}}{\partial(\nabla\phi)}=0.
\end{equation*}
Noting that
\begin{equation*}
 \frac{\partial\Lcal_{\rm QED}}{\partial\phi}=-\rho_c,\qquad
 \frac{\partial\Lcal_{\rm QED}}{\partial(\nabla\phi)}
 =\dot{\vect A}+\nabla\phi=-\vect E,
\end{equation*}
we obtain Gauss's law,
\begin{equation*}
 \nabla\cdot\vect E
 =-\nabla\cdot\dot{\vect A}-\nabla^2\phi=\rho_c.
\end{equation*}
Let us write the electric field as the sum of its transverse
and longitudinal components,
\begin{equation*}
 \vect E=\vect E_T+\vect E_L,
\end{equation*}
where
\begin{equation*}
 \nabla\cdot\vect E_T=0,\qquad
 \nabla\times\vect E_L=0.
\end{equation*}
In the following, we adopt the Coulomb gauge,
$\nabla\cdot\vect A=0$, in which the vector potential
is purely transverse, i.e., $\vect A=\vect A_T$.
It then follows from Eq.~\eqref{eq:EBdef} that
\begin{equation*}
 \vect E=-\dot{\vect A}_T-\nabla\phi.
\end{equation*}
By further noting that $\nabla\cdot\dot{\vect A}_T=0$ and
$\nabla\times\nabla\phi=0$, we have
\begin{equation*}
 \vect E_T=-\dot{\vect A}_T,\qquad
 \vect E_L=-\nabla\phi.
\end{equation*}
Therefore, only $\vect E_L$ enters Gauss's law, which now
takes the form of the Poisson equation,
\begin{equation*}
 -\nabla^2\phi(\vect x,t)=\rho_c(\vect x,t).
\end{equation*}
With the boundary condition $\phi(\vect x,t)\to0$ as
$|\vect x|\to\infty$, we use
the Green function $G_C(\vect x)=1/(4\pi|\vect x|)$ of
$-\nabla^2$ to obtain
\begin{equation*}
 \phi(\vect x,t)=\int\dd^3y\,
 \frac{\rho_c(\vect y,t)}{4\pi|\vect x-\vect y|}.
\end{equation*}
That is, the charge distribution at a given time determines
the longitudinal electric field at the same time.

The energy of the longitudinal field can then be expressed
in terms of the charges. In fact, integration by parts gives
\begin{equation*}
\begin{aligned}
 H_C&\equiv\frac12\int\dd^3x\,\vect E_L^{\,2}
 =\frac12\int\dd^3x\,(\nabla\phi)^2\\
 &=-\frac12\int\dd^3x\,\phi\nabla^2\phi
 =\frac12\int\dd^3x\,\phi\rho_c.
\end{aligned}
\end{equation*}
Substituting the solution for $\phi$ gives the
Coulomb interaction energy
\begin{equation}
 H_C=\frac12\int\dd^3x\,\dd^3y\,
 \frac{\rho_c(\vect x)\rho_c(\vect y)}
      {4\pi|\vect x-\vect y|},
\end{equation}
where the common time argument is omitted. The factor $1/2$
arises from the double counting of each pair of charges.
Products of fields at the same point are understood to be
regularized.

To proceed, we eliminate $\phi$ from the Lagrangian. On
integrating Eq.~\eqref{eq:Lqedcomponents} over space, the
cross term vanishes, since
\begin{equation*}
 \int\dd^3x\,\dot{\vect A}_T\cdot\nabla\phi
 =-\int\dd^3x\,\phi\nabla\cdot\dot{\vect A}_T=0.
\end{equation*}
On the other hand, the Poisson equation gives
\begin{equation*}
 \int\dd^3x\,\left[\frac12(\nabla\phi)^2-\rho_c\phi\right]
 =-H_C.
\end{equation*}
The QED Lagrangian thus reads
\begin{equation*}
\thinmuskip=1mu\medmuskip=1mu\thickmuskip=2mu
\begin{aligned}
 L_{\rm QED}={}&\sum_r\int\dd^3x\,
 \psi_r^\dagger\big[\ii\partial_t
 -\vect\alpha\cdot(-\ii\nabla-q_r\vect A_T)
 -\beta_D m_r\big]\psi_r\\
 &+\frac12\int\dd^3x\,
 \big(\dot{\vect A}_T^{\,2}-\vect B_{\rm em}^{\,2}\big)
 -H_C.
\end{aligned}
\end{equation*}
The canonical momenta conjugate to $\psi_r$ and $\vect A_T$
are, respectively,
\begin{equation*}
 \pi_r=\frac{\delta L_{\rm QED}}{\delta\dot\psi_r}
 =\ii\psi_r^\dagger,\quad
 \vect\Pi_T=\frac{\delta L_{\rm QED}}
 {\delta\dot{\vect A}_T}
 =\dot{\vect A}_T=-\vect E_T.
\end{equation*}
Performing the Legendre transformation, we obtain
\begin{align}
 H_{\rm QED}
 ={}&\sum_r\int\dd^3x\,\pi_r\dot\psi_r
 +\int\dd^3x\,\vect\Pi_T\cdot\dot{\vect A}_T
 -L_{\rm QED} \nonumber \\
 ={}&\sum_r\int\dd^3x\,\psi_r^\dagger
 \big[\vect\alpha\cdot(-\ii\nabla-q_r\vect A_T)
 +\beta_D m_r\big]\psi_r \nonumber \\
 &+H_C+H_{\rm rad},
\label{eq:qedcanonical_m}
\end{align}
where
\begin{equation*}
 H_{\rm rad}=\frac12\int\dd^3x\,
 \big(\vect E_T^{\,2}+\vect B_{\rm em}^{\,2}\big)
\end{equation*}
is the free radiation Hamiltonian. Note that $-H_C$ in
$L_{\rm QED}$ gives rise to $+H_C$ in $H_{\rm QED}$, since
the Coulomb energy involves no time derivative. The
independent variables of the electromagnetic field are thus
the two transverse components of $\vect A$.

\subsection{The nonrelativistic QED Hamiltonian}
\label{sec:pauli}

For an electron in an atom, both the kinetic and binding
energies are small compared with its rest energy $m_e$. Let
us first consider the nonrelativistic limit for a Dirac
particle of mass $m$ and charge $q$ in given potentials
$\phi$ and $\vect A$. This will give us the kinetic energy
and the spin coupling to be used when we return to the
quantized field in Eq.~\eqref{eq:qedcanonical_m}. Throughout
this work we use the physical masses and charges and neglect
radiative corrections.

Variation of the action with respect to $\bar\psi$ in
Eq.~\eqref{eq:Lqed} gives the Dirac equation
\begin{equation}
 (\ii\slashed D-m)\psi=0.
\label{eq:DiracEL}
\end{equation}
Using $A_\mu=(\phi,-\vect A)$, we have
\begin{equation*}
 \ii\slashed D=\gamma^0(\ii\partial_t-q\phi)
 -\vect\gamma\cdot(-\ii\nabla-q\vect A).
\end{equation*}
Multiplying Eq.~\eqref{eq:DiracEL} from the left by
$\gamma^0$, we obtain its Schr\"odinger form,
\begin{equation}
 \ii\partial_t\psi
 =\left[\vect\alpha\cdot(-\ii\nabla-q\vect A)
              +\beta_Dm+q\phi\right]\psi .
\label{eq:DiracSch}
\end{equation}
In the Dirac representation,
\begin{equation*}
 \beta_D=\begin{pmatrix}I_2&0\\0&-I_2\end{pmatrix},\qquad
 \alpha^i=\begin{pmatrix}0&\sigma^i\\\sigma^i&0\end{pmatrix}.
\end{equation*}
We use the Pauli matrices
\begin{equation*}
 \sigma^1=\begin{pmatrix}0&1\\1&0\end{pmatrix},\quad
 \sigma^2=\begin{pmatrix}0&-\ii\\\ii&0\end{pmatrix},\quad
 \sigma^3=\begin{pmatrix}1&0\\0&-1\end{pmatrix}.
\end{equation*}
Here
$\sigma^i\sigma^j=\delta_{ij}I_2+
\ii\epsilon^{ijk}\sigma^k$.
In the absence of an external field, the energy of a free
particle on the positive-energy branch reads
$\sqrt{m^2+\vect p^{\,2}}=m+\vect p^{\,2}/(2m)+\cdots$. It
is thus convenient to single out the phase due to the rest
energy and write the Dirac field in terms of the
two-component spinors $\varphi$ and $\chi$ as
\begin{equation*}
 \psi=\ee^{-\ii mt}\begin{pmatrix}\varphi\\\chi\end{pmatrix}.
\end{equation*}

Denote the kinetic momentum by
$\vect\pi=-\ii\nabla-q\vect A$. The time derivative acting
on $\ee^{-\ii mt}$ cancels the rest energy in the upper two
components of Eq.~\eqref{eq:DiracSch}. We have
\begin{equation*}
 \ii\partial_t\begin{pmatrix}\varphi\\\chi\end{pmatrix}
 =\begin{pmatrix}q\phi&\vect\sigma\cdot\vect\pi\\
 \vect\sigma\cdot\vect\pi&q\phi-2m\end{pmatrix}
 \begin{pmatrix}\varphi\\\chi\end{pmatrix}.
\end{equation*}
The two coupled equations read
\begin{subequations}\label{eq:smallcomponent}
\begin{align}
 (\ii\partial_t-q\phi)\varphi&=\vect\sigma\cdot\vect\pi\,\chi,\label{eq:upper}\\
 (2m+\ii\partial_t-q\phi)\chi&=\vect\sigma\cdot\vect\pi\,\varphi.\label{eq:lower}
\end{align}
\end{subequations}
For a free particle at rest, the two energies, after
subtraction of $m$, are 0 and $-2m$. Here we are concerned
with the solutions connected continuously to the former.
Denote by $p_{\rm typ}$ a typical kinetic momentum, by
$\varepsilon_{\rm typ}$ the energy measured from $m$, and by
$\omega_{\rm typ}$ a typical frequency of the applied field.
In the nonrelativistic regime we have
\begin{equation}
 \max(p_{\rm typ},|\varepsilon_{\rm typ}|,\omega_{\rm typ})\ll m
\label{eq:nrscales}
\end{equation}
and neglect pair creation. For weak and slowly varying
fields, the action of $\mathcal K=\ii\partial_t-q\phi$ on
$\vect\sigma\cdot\vect\pi\,\varphi$ is small compared with
that of $2m$. We can then solve Eq.~\eqref{eq:lower} by
iteration, giving
\begin{equation*}
 \chi=(2m+\mathcal K)^{-1}\vect\sigma\cdot\vect\pi\,\varphi
 =\frac1{2m}\left(1-\frac{\mathcal K}{2m}+\cdots\right)
                  \vect\sigma\cdot\vect\pi\,\varphi .
\end{equation*}
Here, $\partial_t$ in $\mathcal K$ acts on the vector
potential as well as on the spinor. To the lowest order we
have
\begin{equation}
 \chi\simeq\frac{\vect\sigma\cdot\vect\pi}{2m}\varphi.
\label{eq:smallchi}
\end{equation}
Thus $\chi$ is smaller than $\varphi$ by a factor of order
$p_{\rm typ}/m$. Inserting Eq.~\eqref{eq:smallchi} into
Eq.~\eqref{eq:upper} gives
\begin{equation*}
 \ii\dot\varphi=
 \left[q\phi+\frac{(\vect\sigma\cdot\vect\pi)^2}{2m}\right]\varphi.
\end{equation*}
The components of $\vect\pi$ need not commute. Using the
Pauli matrix identity, we have
\begin{equation*}
 (\vect\sigma\cdot\vect\pi)^2
 =(\delta_{ij}I_2+\ii\epsilon^{ijk}\sigma^k)\pi_i\pi_j
 =\vect\pi^2+\frac{\ii}{2}\epsilon^{ijk}\sigma^k[\pi_i,\pi_j].
\end{equation*}
The symmetric part of $\pi_i\pi_j$ drops out of the second
term by antisymmetry of $\epsilon^{ijk}$. Acting on a test
function $u$, one has $[\partial_i,(\vect A)_j]u=
[\partial_i(\vect A)_j]u$. It follows that
\begin{equation*}
 [\pi_i,\pi_j]=\ii q[\partial_i(\vect A)_j-\partial_j(\vect A)_i]
 =\ii q\epsilon^{ijk}B_{{\rm em},k}.
\end{equation*}
Using $\sum_{ij}\epsilon^{ijk}\epsilon^{ijl}=2\delta_{kl}$,
we obtain
\begin{equation}
 (\vect\sigma\cdot\vect\pi)^2=\vect\pi^2-q\vect\sigma\cdot\vect B_{\rm em},
\label{eq:pauliidentity}
\end{equation}
and the upper-component Hamiltonian becomes
\begin{equation}
 h_{\rm P}=q\phi+\frac{\vect\pi^2}{2m}
                   -\frac{q}{2m}\vect\sigma\cdot\vect B_{\rm em}.
\label{eq:PauliMain}
\end{equation}
This is just the Pauli Hamiltonian, which can also be
obtained via the Foldy--Wouthuysen transformation~\cite{FW}.
In particular, for an electron, $q=-e$, and the magnetic
term reads $+e\vect\sigma\cdot\vect B_{\rm em}/(2m_e)$.

There is one more point concerning the normalization of the
two-component field. In the Dirac norm we have
$\int\dd^3x\,\chi^\dagger\chi$ in addition to
$\int\dd^3x\,\varphi^\dagger\varphi$. By
Eq.~\eqref{eq:smallchi} and the Hermiticity of
$\vect\sigma\cdot\vect\pi$,
\begin{equation*}
 \int\dd^3x\,\chi^\dagger\chi
 \simeq\int\dd^3x\,\varphi^\dagger
 \frac{(\vect\sigma\cdot\vect\pi)^2}{4m^2}\varphi.
\end{equation*}
Therefore,
$\int\dd^3x\,\psi^\dagger\psi=\int\dd^3x\,\eta^\dagger\eta$
to this order, provided that
\begin{equation*}
 \eta\simeq\left[1+\frac{(\vect\sigma\cdot\vect\pi)^2}{8m^2}\right]
       \varphi.
\end{equation*}

The difference between $\eta$ and $\varphi$ is of second
order in the velocity. It affects neither the Pauli
Hamiltonian to the order considered here nor the currents to
first order in the velocity in Sec.~\ref{sec:matching}.

Let us now return to the quantized transverse field and the
Coulomb interaction. The two-component particle field
$\eta_r$ annihilates a particle of species
$r$~\cite{Caswell1986}. Its equal-time anticommutation
relation reads
\begin{equation}
 \{\eta_{rs}(\vect x),\eta^\dagger_{r's'}(\vect y)\}
 =\delta_{rr'}\delta_{ss'}\delta^{(3)}(\vect x-\vect y),
\label{eq:etacar}
\end{equation}
where $s,s'=1,2$ label the spin components. Two annihilation
operators anticommute. To the order retained, the charge
density is
\begin{equation*}
 \rho_{\rm NR}(\vect x)=\sum_r q_r\eta_r^\dagger(\vect x)\eta_r(\vect x).
\end{equation*}
In Eq.~\eqref{eq:PauliMain}, $q\phi$ is the potential energy
of a particle in a prescribed scalar potential. In
Eq.~\eqref{eq:qedcanonical_m}, on the other hand, the
charges themselves produce the potential. A summation of
$q\phi$ over all particles would count the interaction of
each pair twice. We thus keep $H_C$ and sum only the kinetic
energies and the magnetic couplings. Omitting the rest
energies, we obtain the nonrelativistic QED Hamiltonian
\begin{align}
 H_{\rm NR}={}&H_{\rm rad}
 +\sum_r\int\dd^3x\,\eta_r^\dagger
 \frac{(-\ii\nabla-q_r\vect A_T)^2}{2m_r}\eta_r
 \nonumber\\
 &+\frac12\int\dd^3x\,\dd^3y\,G_C(\vect x-\vect y):\rho_{\rm NR}(\vect x)\rho_{\rm NR}(\vect y):
 \nonumber\\
 &-\sum_r\frac{q_r}{2m_r}\int\dd^3x\,
 \eta_r^\dagger\vect\sigma\cdot\vect B_{\rm em}\eta_r.
\label{eq:NRfield}
\end{align}
Here the colons denote normal ordering with respect to the
particle vacuum. Its role in removing the Coulomb
self-interaction will be seen below.

\subsection{Pauli--Fierz Hamiltonian}
How does the field Hamiltonian in Eq.~\eqref{eq:NRfield} act
on the atomic wave function? Consider, for simplicity, $N$
identical particles of one species and write $z=(\vect x,s)$
and $\eta(z)=\eta_s(\vect x)$. For a state $\ket{\Psi_N}$
with $N$ particles, the wave function reads
\begin{equation}
 \Psi_N(z_1,\ldots,z_N)=
 \frac{\bra{0_{\rm m}}\eta(z_N)\cdots\eta(z_1)\ket{\Psi_N}}{\sqrt{N!}},
\label{eq:Nstate}
\end{equation}
where $\ket{0_{\rm m}}$ denotes the matter vacuum.\footnote{For two particles in orthonormal orbitals $u$ and $v$, the
numerator is $u(z_1)v(z_2)-v(z_1)u(z_2)$. Its squared norm
is 2, which accounts for the factor $1/\sqrt{2!}$ in this case.} Since the
$\eta$'s anticommute, exchanging any two arguments changes
the sign of $\Psi_N$. Only the matter variables are contracted
in Eq.~\eqref{eq:Nstate}, so that the wave function still
takes values in the photon Fock space.

Let $h$ be a one-particle operator, possibly containing spin
matrices and spatial derivatives. Its field representation is
\begin{equation*}
 H_1=\int\dd^3x\,\eta^\dagger(\vect x)h\,\eta(\vect x).
\end{equation*}
To obtain its action on $\Psi_N$, we commute $H_1$
successively through the annihilation operators in
Eq.~\eqref{eq:Nstate}. By using the identity
$[A,BC]=\{A,B\}C-B\{A,C\}$, we have
\begin{equation*}
\begin{aligned}
 {}[\eta_s(\vect x),H_1]
 ={}&\sum_{s'}\int\dd^3y\,
 \{\eta_s(\vect x),\eta_{s'}^\dagger(\vect y)\}
 (h\eta)_{s'}(\vect y)\\
 &-\sum_{s'}\int\dd^3y\,\eta_{s'}^\dagger(\vect y)
 \{\eta_s(\vect x),(h\eta)_{s'}(\vect y)\}.
\end{aligned}
\end{equation*}
In the second line, $h$ acts on the spin and spatial
variables at $\vect y$. The photon operators in $h$ commute
with $\eta_s(\vect x)$. We are thus left with the
anticommutator of two annihilation operators, which
vanishes. In the first line, Eq.~\eqref{eq:etacar} sets
$s'=s$ and $\vect y=\vect x$. Consequently,
\begin{equation}
 [\eta_s(\vect x),H_1]=(h\eta)_s(\vect x).
\label{eq:onebody}
\end{equation}
Each time we commute the Hamiltonian through an annihilation
operator, $\eta(z_a)$ is replaced by $(h\eta)(z_a)$. The
term with $H_1$ at the far left vanishes by
$\bra{0_{\rm m}}H_1=0$. We are thus left with
\begin{equation*}
 \frac{\bra{0_{\rm m}}\eta(z_N)\cdots\eta(z_1)H_1
 \ket{\Psi_N}}{\sqrt{N!}}
 =\sum_{a=1}^N h_a\Psi_N,
\end{equation*}
where $h_a$ acts on the $a$th argument of $\Psi_N$.

Similarly, Eq.~\eqref{eq:etacar} gives for the charge
density of each species
\begin{equation*}
 [\eta_{rs}(\vect x),\rho_{\rm NR}(\vect y)]
 =q_r\delta^{(3)}(\vect x-\vect y)\eta_{rs}(\vect x).
\end{equation*}
The charge density thus acts on the wave function by
multiplication with
$\sum_a q_a\delta^{(3)}(\vect y-\vect r_a)$. In a product of
two densities, the two particle labels may coincide. To
separate out this term, we use the anticommutation relations
once more, giving
\begin{equation*}
\begin{aligned}
 \rho_{\rm NR}(\vect x)\rho_{\rm NR}(\vect y)
 ={}&:\rho_{\rm NR}(\vect x)\rho_{\rm NR}(\vect y):\\
 &+\delta^{(3)}(\vect x-\vect y)
 \sum_r q_r^2\eta_r^\dagger(\vect x)\eta_r(\vect x).
\end{aligned}
\end{equation*}
On integration with $G_C(\vect x-\vect y)/2$, the second
term gives $\tfrac12 G_C(\vect 0)\sum_a q_a^2$, a constant
for a given regulator and fixed particle numbers. This is
just the Coulomb self-interaction removed by normal
ordering. The interaction between distinct particles then
reads
\begin{equation*}
 V_C
 =\frac12\sum_{a\ne b}q_aq_b
 G_C(\vect r_a-\vect r_b)=\sum_{a<b}\frac{q_aq_b}
 {4\pi|\vect r_a-\vect r_b|}.
\end{equation*}

Here the particle labels run over all species. Writing
$\vect p_a=-\ii\nabla_a$ and summing over all particles, we
obtain the Pauli--Fierz Hamiltonian
\begin{equation}
\begin{aligned}
 H_{\rm PF}={}&H_{\rm rad}
 +\sum_a\frac{[\vect p_a-q_a\vect A_T(\vect r_a)]^2}{2m_a}\\
 &-\sum_a\frac{q_a}{2m_a}\vect\sigma_a\cdot\vect B_{\rm em}(\vect r_a)
 +V_C.
\end{aligned}
\label{eq:PF}
\end{equation}
The wave function satisfies
\begin{equation*}
 \ii\partial_t\Psi_N=H_{\rm PF}\Psi_N .
\end{equation*}
Thus Eqs.~\eqref{eq:NRfield} and \eqref{eq:PF} describe the
same Hamiltonian in the field and particle representations,
respectively, for fixed particle numbers.

For later use, we expand the kinetic energy of one particle,
\begin{equation*}
\thinmuskip=2.5mu\medmuskip=3mu\thickmuskip=4mu
 \frac{(\vect p-q\vect A_T)^2}{2m}
 =\frac{\vect p^{\,2}}{2m}+\frac{q^2\vect A_T^{\,2}}{2m}-\frac{q}{2m}(\vect p\cdot\vect A_T+\vect A_T\cdot\vect p).
\end{equation*}
In the Coulomb gauge we have
$\vect p\cdot\vect A_T-\vect A_T\cdot\vect p
=-\ii\nabla\cdot\vect A_T=0$.
The term linear in the vector potential thus reads
$-(q/m)\vect A_T\cdot\vect p$. As will be seen below, this
term and the one quadratic in $\vect A_T$ are both needed to
recover the free kinetic energy.

\subsection{Dipole approximation}
\label{sec:dipole}

Consider a neutral atom with $N_e$ electrons and a nucleus
of charge $N_e e$ fixed at $\vect R$. For the electronic
motion we treat the nucleus as a point charge and neglect
its recoil and magnetic moment. Let
$\vect x_a=\vect r_a-\vect R$ be the position of electron
$a$ relative to the nucleus. In the absence of radiation,
Eq.~\eqref{eq:PF} gives
\begin{equation}
 H_{\rm at}=\sum_a\frac{\vect p_a^{\,2}}{2m_e}
 -\sum_a\frac{N_e e^2}{4\pi|\vect x_a|}+\sum_{a<b}\frac{e^2}{4\pi|\vect x_a-\vect x_b|}.
\label{eq:Hat}
\end{equation}
For a neutral atom the dipole moment is independent of the
origin. In fact,
\begin{equation}
 \vect d=N_e e\vect R-e\sum_a(\vect R+\vect x_a)
        =-e\sum_a\vect x_a .
\label{eq:dipole}
\end{equation}

Let $a_{\rm at}$ be the typical size of the atom in the
states under consideration. For a radiation mode of wave
number $k$ with $ka_{\rm at}\ll1$, we expand the vector
potential about the nuclear position,
\begin{equation*}
 \vect A_T(\vect R+\vect x_a)=\vect A_T(\vect R)
 +(\vect x_a\cdot\nabla)\vect A_T(\vect R)+\cdots .
\end{equation*}
For a plane wave, taking the gradient amounts to
multiplication by $\ii\vect k$. The second term is thus of
relative order $ka_{\rm at}$ for a typical nonvanishing
dipole matrix element. For an allowed electric dipole
transition we keep the first term and neglect the magnetic
interaction. When the electric dipole matrix element
vanishes, one has to reconsider both approximations. The
quantized radiation field involves modes of arbitrarily
short wavelengths. We thus restrict the mode sum to
$0<k<\Lambda$, with
\begin{equation}
 \omega_0\ll\Lambda\ll\min(a_{\rm at}^{-1},m_e).
\label{eq:cut}
\end{equation}
Here $\omega_0$ is the transition frequency of interest.
This restriction applies only to the transverse field. In
particular, it leaves the Coulomb potential in
Eq.~\eqref{eq:Hat} unchanged. Denoting the sum of the two
potential energies therein by $V_{\rm at}$, we have
\begin{equation}
 H_{\rm min}^{\rm dip}=
 \sum_a\frac{[\vect p_a+e\vect A_{T,\Lambda}(\vect R)]^2}{2m_e}
 +V_{\rm at}+H_{{\rm rad},\Lambda},
\label{eq:mindip}
\end{equation}
where the mode sums in $\vect A_{T,\Lambda}$ and
$H_{{\rm rad},\Lambda}$ extend over the same range. Note
that we have kept the $\vect A_{T,\Lambda}^{\,2}$ term. The
dipole approximation concerns the variation of the field
over the atom and does not amount to an expansion in powers
of $\vect A_{T,\Lambda}$.

To see how the coupling to $\vect d$ arises, let us make the
Power--Zienau--Woolley transformation in the electric-dipole
approximation~\cite{Andrews},
\begin{equation}
 H_{\rm dip}=U H_{\rm min}^{\rm dip}U^\dagger,\qquad
 U=\exp[-\ii\vect d\cdot\vect A_{T,\Lambda}(\vect R)] .
\label{eq:Ud}
\end{equation}
Both the electron momenta and the momentum conjugate to the
transverse field change under this transformation. To
evaluate the latter change, we need the equal-time field
commutator.

For the normalization of the radiation modes we adopt a
periodic box of volume $\mathcal V=L^3$, with the
large-volume limit to be taken at the end. We keep the
free-space Coulomb potential. For each
$\vect k=2\pi\vect n/L$ in the range of Eq.~\eqref{eq:cut},
let $\vect\epsilon_{\vect k\lambda}$ ($\lambda=1,2$) be two
real orthonormal vectors perpendicular to $\vect k$. Since
$\vect k$ and $-\vect k$ have the same transverse plane, we
can choose
$\vect\epsilon_{-\vect k\lambda}=\vect\epsilon_{\vect k\lambda}$.
The projection onto this plane reads
\begin{equation}
 \sum_{\lambda=1}^2\epsilon_{\vect k\lambda,i}
 \epsilon_{\vect k\lambda,j}=\delta_{ij}-\widehat k_i\widehat k_j ,
\label{eq:transproj}
\end{equation}
where $\widehat{\vect k}=\vect k/|\vect k|$. In the
coordinate representation, the corresponding projection
kernel reads
\begin{equation}
 \delta^{T,\Lambda}_{ij}(\vect x)=
 \frac1{\mathcal V}\sum_{\vect k}^{\Lambda}
 (\delta_{ij}-\widehat k_i\widehat k_j)
 \ee^{\ii\vect k\cdot\vect x}.
\label{eq:Tkernel}
\end{equation}
The superscript $\Lambda$ on a sum indicates the above
restriction on $|\vect k|$. For any transverse field $\vect f$
constructed from these modes,
\begin{equation}
 \int_{\mathcal V}\dd^3y\,
 \delta^{T,\Lambda}_{ij}(\vect x-\vect y)f_j(\vect y)
 =f_i(\vect x).
\label{eq:project}
\end{equation}
The above kernel thus replaces the delta function in the
equal-time commutator of the transverse field,
\begin{equation}
 [A_{T,\Lambda,i}(\vect x),\Pi_{T,\Lambda,j}(\vect y)]
 =\ii\delta^{T,\Lambda}_{ij}(\vect x-\vect y).
\label{eq:fieldcomm}
\end{equation}
For later use, we denote the transverse part of the point
dipole density $\vect d\,\delta^{(3)}(\vect x-\vect R)$ by
\begin{equation}
 P_{T,\Lambda,i}(\vect x)=
 \delta^{T,\Lambda}_{ij}(\vect x-\vect R)d_j .
\label{eq:Pt}
\end{equation}

Writing $F=-\ii\vect d\cdot\vect A_{T,\Lambda}(\vect R)$, we
expand $UXU^\dagger=X+[F,X]+\frac12[F,[F,X]]+\cdots$
for each momentum operator $X$. Using
$[d_i,p_{a,j}]=-\ii e\delta_{ij}$ and Eq.~\eqref{eq:fieldcomm},
we have
\begin{equation*}
\begin{aligned}
 &{}[F,p_{a,j}]=-\ii[d_i,p_{a,j}]A_{T,\Lambda,i}(\vect R)
 =-eA_{T,\Lambda,j}(\vect R),\\
 &[F,\Pi_{T,\Lambda,j}(\vect x)]
 =d_i\delta^{T,\Lambda}_{ij}(\vect R-\vect x)
 =P_{T,\Lambda,j}(\vect x).
\end{aligned}
\end{equation*}
Here we have used
$\delta^{T,\Lambda}_{ij}(\vect x)
=\delta^{T,\Lambda}_{ji}(-\vect x)$.
Since both $\vect A_{T,\Lambda}$ and $\vect d$ commute with
$F$, all higher commutators vanish. We thus obtain
\begin{equation}
\begin{aligned}
 U\vect p_aU^\dagger&=\vect p_a-e\vect A_{T,\Lambda}(\vect R),\\
 U\vect\Pi_{T,\Lambda}(\vect x)U^\dagger
 &=\vect\Pi_{T,\Lambda}(\vect x)+\vect P_{T,\Lambda}(\vect x).
\end{aligned}
\label{eq:Utransforms}
\end{equation}
Since $U$ commutes with $\vect A_{T,\Lambda}$, the change in
$\vect p_a$ just cancels the vector potential in the kinetic
energy of Eq.~\eqref{eq:mindip}. This, together with the
Coulomb potential, gives $H_{\rm at}$. The magnetic field is
also unchanged.\footnote{As $U$ commutes with
$\vect A_{T,\Lambda}(\vect x)$ at any point $\vect x$, it
also commutes with its curl,
$\vect B_{\rm em}(\vect x)=\nabla\times\vect A_{T,\Lambda}(\vect x)$.}

Let us now consider the transverse electric field. In the
original representation we have
$\vect E_{T,\Lambda}=-\vect\Pi_{T,\Lambda}$. By
Eq.~\eqref{eq:Utransforms},
\begin{equation}
 \vect E_{T,\Lambda}^{\rm dip}
 \equiv U\vect E_{T,\Lambda}U^\dagger=-\vect\Pi_{T,\Lambda}-\vect P_{T,\Lambda}.
\label{eq:Edip}
\end{equation}
Here $\vect\Pi_{T,\Lambda}$ on the right-hand side is the
canonical momentum in terms of which we write the
transformed Hamiltonian. Its negative is now the transverse
electric displacement field, i.e.,
\begin{equation}
 \vect D_{T,\Lambda}
 \equiv\vect E_{T,\Lambda}^{\rm dip}+\vect P_{T,\Lambda}
 =-\vect\Pi_{T,\Lambda}.
\label{eq:Ddef}
\end{equation}

The transformation of the radiation energy follows directly
from Eq.~\eqref{eq:Edip},
\begin{equation}
\thinmuskip=1.5mu\medmuskip=1.5mu\thickmuskip=2mu
\begin{aligned}
U H_{{\rm rad},\Lambda}U^\dagger
 ={}&\frac12\int_{\mathcal V}\dd^3x\,
 \big[(\vect D_{T,\Lambda}-\vect P_{T,\Lambda})^2
 +\vect B_{\rm em}^{\,2}\big]\\
 ={}&H_{{\rm rad},\Lambda}+H_{\rm pol}-\int_{\mathcal V}\dd^3x\,
 \vect D_{T,\Lambda}\cdot\vect P_{T,\Lambda},
\end{aligned}
\label{eq:Hpol}
\end{equation}
where
\begin{equation*}
 H_{{\rm rad},\Lambda}
 =\frac12\int_{\mathcal V}\dd^3x\,
 \big(\vect D_{T,\Lambda}^{\,2}
 +\vect B_{\rm em}^{\,2}\big)
\end{equation*}
and
\begin{equation}
 H_{\rm pol}=\frac12\int_{\mathcal V}\dd^3x\,
 \vect P_{T,\Lambda}^{\,2}(\vect x)
\label{eq:poldef}
\end{equation}
are the free radiation Hamiltonian and the polarization
energy, respectively.

Substituting Eq.~\eqref{eq:Pt} into the last term of
Eq.~\eqref{eq:Hpol} and making use of
Eq.~\eqref{eq:project}, we have
\begin{equation*}
\begin{aligned}
 &\int_{\mathcal V}\dd^3x\,
 \vect D_{T,\Lambda}(\vect x)\cdot
 \vect P_{T,\Lambda}(\vect x)\\
 &\quad=d_j\int_{\mathcal V}\dd^3x\,
 \delta_{ji}^{T,\Lambda}(\vect R-\vect x)
 D_{T,\Lambda,i}(\vect x)=\vect d\cdot\vect D_{T,\Lambda}(\vect R).
\end{aligned}
\end{equation*}
We thus arrive at the atom--radiation Hamiltonian in the
electric-dipole approximation,
\begin{equation}
 H_{\rm dip}=H_{\rm at}+H_{\rm pol}
 +H_{{\rm rad},\Lambda}-\vect d\cdot\vect D_{T,\Lambda}(\vect R).
\label{eq:dipham}
\end{equation}

To proceed, we express Eq.~\eqref{eq:dipham} in terms of the
photon creation and annihilation operators. Hereafter we
label a mode by $\ell=(\vect k,\lambda)$, with
$\omega_\ell=|\vect k|$ and
$\vect\epsilon_\ell=\vect\epsilon_{\vect k\lambda}$ being
its frequency and polarization vector, respectively. The
annihilation and creation operators $a_\ell$ and
$a_\ell^\dagger$ satisfy
\begin{equation*}
 [a_\ell,a_{\ell'}^\dagger]=\delta_{\ell\ell'},
 \qquad [a_\ell,a_{\ell'}]=0.
\end{equation*}
Denoting
$a_\ell(\vect x)=a_\ell\ee^{\ii\vect k\cdot\vect x}$, we
have the following mode expansions of $\vect A_{T,\Lambda}$
and $\vect D_{T,\Lambda}$, respectively,\footnote{In the
usual expression $-\vect d\cdot\vect E^{(0)}_T$, the
electric field refers to the free radiation field
$\vect E_{T,\Lambda}^{(0)}
\equiv-\ii[H_{{\rm rad},\Lambda},\vect A_{T,\Lambda}]
=-\vect\Pi_{T,\Lambda}=\vect D_{T,\Lambda}$.
The physical transverse electric field in the dipole
representation is
$\vect E_{T,\Lambda}^{\rm dip}
=\vect D_{T,\Lambda}-\vect P_{T,\Lambda}$.}
\begin{subequations}\label{eq:Dmodes}
\begin{align}
 \vect A_{T,\Lambda}(\vect x)
 &=\sum_\ell^\Lambda
 \frac{\vect\epsilon_\ell}{\sqrt{2\omega_\ell\mathcal V}}
 \big[a_\ell(\vect x)+a_\ell^\dagger(\vect x)\big],
 \label{eq:Amodes}\\
 \vect D_{T,\Lambda}(\vect x)
 &=\ii\sum_\ell^\Lambda
 \sqrt{\frac{\omega_\ell}{2\mathcal V}}\,
 \vect\epsilon_\ell
 \big[a_\ell(\vect x)-a_\ell^\dagger(\vect x)\big].
 \label{eq:Dmodes_explicit}
\end{align}
\end{subequations}

To check the normalization in Eq.~\eqref{eq:Dmodes}, let us
evaluate the field commutator. Noting
$\vect\Pi_{T,\Lambda}=-\vect D_{T,\Lambda}$, we have
\begin{equation*}
\begin{aligned}
 &[A_{T,\Lambda,i}(\vect x),
   \Pi_{T,\Lambda,j}(\vect y)]\\
 &\quad=\frac{\ii}{2\mathcal V}
 \sum_\ell^\Lambda\epsilon_{\ell,i}\epsilon_{\ell,j}
 \big[\ee^{\ii\vect k\cdot(\vect x-\vect y)}
 +\ee^{-\ii\vect k\cdot(\vect x-\vect y)}\big]\\
 &\quad=\frac{\ii}{\mathcal V}
 \sum_{\vect k}^\Lambda
 (\delta_{ij}-\widehat k_i\widehat k_j)
 \ee^{\ii\vect k\cdot(\vect x-\vect y)}=\ii\delta_{ij}^{T,\Lambda}(\vect x-\vect y),
\end{aligned}
\end{equation*}
in agreement with Eq.~\eqref{eq:fieldcomm}. To obtain the
second equality, we have changed $\vect k$ to $-\vect k$ in
the second term and used Eq.~\eqref{eq:transproj}.

We next evaluate the free radiation Hamiltonian,
\begin{equation*}
 H_{{\rm rad},\Lambda}
 =\frac12\int_{\mathcal V}\dd^3x\,
 \big(\vect D_{T,\Lambda}^{\,2}
 +\vect B_{\rm em}^{\,2}\big).
\end{equation*}
Taking the curl of Eq.~\eqref{eq:Amodes}, we obtain
\begin{equation}
 \vect B_{\rm em}(\vect x)
 =\ii\sum_\ell^\Lambda
 \frac{\vect k\times\vect\epsilon_\ell}
 {\sqrt{2\omega_\ell\mathcal V}}\big[a_\ell(\vect x)-a_\ell^\dagger(\vect x)\big].
\label{eq:Bmodes}
\end{equation}
For later use we denote $\bar\ell=(-\vect k,\lambda)$. In
carrying out the spatial integration we use
\begin{equation*}
 \int_{\mathcal V}\dd^3x\,
 \ee^{\ii(\vect k-\vect k')\cdot\vect x}
 =\mathcal V\delta_{\vect k\vect k'}.
\end{equation*}
For a product $a_\ell^\dagger a_{\ell'}$ we thus have
$\vect k'=\vect k$, while for $a_\ell a_{\ell'}$ we have
$\vect k'=-\vect k$. In either case the scalar product of
the polarization vectors gives $\delta_{\lambda\lambda'}$.
It follows from Eq.~\eqref{eq:Dmodes_explicit} that
\begin{equation}
\thinmuskip=1.5mu\medmuskip=1.5mu\thickmuskip=2mu
 \tfrac12\int_{\mathcal V}\dd^3x\,
 \vect D_{T,\Lambda}^{\,2}
 =\sum_\ell^\Lambda\tfrac{\omega_\ell}{4}
 (a_\ell^\dagger a_\ell+a_\ell a_\ell^\dagger-a_\ell a_{\bar\ell}
 -a_\ell^\dagger a_{\bar\ell}^\dagger).
\label{eq:Delectric}
\end{equation}
For the magnetic field, we further use the transversality
of the polarization vectors, which gives
\begin{equation*}
 (\vect k\times\vect\epsilon_{\vect k\lambda})
 \cdot(\vect k\times\vect\epsilon_{\vect k\lambda'})
 =|\vect k|^2\delta_{\lambda\lambda'}.
\end{equation*}
Note that for $\vect k'=-\vect k$ the second cross product
changes sign. This, together with $\omega_\ell=|\vect k|$,
gives
\begin{equation}
\thinmuskip=1.5mu\medmuskip=1.5mu\thickmuskip=2mu
 \tfrac12\int_{\mathcal V}\dd^3x\,
 \vect B_{\rm em}^{\,2}
 =\sum_\ell^\Lambda\tfrac{\omega_\ell}{4}
 (a_\ell^\dagger a_\ell+a_\ell a_\ell^\dagger+a_\ell a_{\bar\ell}
 +a_\ell^\dagger a_{\bar\ell}^\dagger).
\label{eq:Bmagnetic}
\end{equation}
On adding Eqs.~\eqref{eq:Delectric} and
\eqref{eq:Bmagnetic}, the terms involving two creation or
two annihilation operators cancel. We are thus left with
\begin{equation}
\thinmuskip=2mu\medmuskip=2mu\thickmuskip=3mu
 H_{{\rm rad},\Lambda}
 =\sum_\ell^\Lambda\frac{\omega_\ell}{2}
 (a_\ell^\dagger a_\ell+a_\ell a_\ell^\dagger)=\sum_\ell^\Lambda\omega_\ell
 \big(a_\ell^\dagger a_\ell+\tfrac12\big).
\label{eq:Hradmodes}
\end{equation}
Each photon mode therefore corresponds to an independent
harmonic oscillator of frequency $\omega_\ell$.

It remains to evaluate the polarization energy. Substitution
of Eq.~\eqref{eq:Pt} into Eq.~\eqref{eq:poldef} gives
\begin{equation*}
 H_{\rm pol}=\frac12 d_jd_k\int_{\mathcal V}\dd^3x\,
 \delta_{ij}^{T,\Lambda}(\vect x-\vect R)\delta_{ik}^{T,\Lambda}(\vect x-\vect R).
\end{equation*}
The transverse projection leaves an already transverse field
unchanged. It thus follows from Eq.~\eqref{eq:project} that
\begin{equation}
\begin{aligned}
 H_{\rm pol}
 &=\frac12 d_i\delta_{ij}^{T,\Lambda}(\vect 0)d_j=\frac1{2\mathcal V}\sum_{\vect k}^\Lambda
 d_i(\delta_{ij}-\widehat k_i\widehat k_j)d_j\\
 &=\frac1{2\mathcal V}\sum_\ell^\Lambda
 (\vect d\cdot\vect\epsilon_\ell)^2,
\end{aligned}
\label{eq:polmodes}
\end{equation}
where we have used Eqs.~\eqref{eq:Tkernel}
and \eqref{eq:transproj} in the last two equalities.

In the continuum limit,
$\mathcal V^{-1}\sum_{\vect k}\to
\int\dd^3k/(2\pi)^3$.
Using the angular integral
\begin{equation*}
 \int\dd\Omega_{\vect k}\,
 \widehat k_i\widehat k_j
 =\frac{4\pi}{3}\delta_{ij},
\end{equation*}
we obtain, for a spherical cutoff,
\begin{equation*}
 H_{\rm pol}
 =\frac{\vect d^{\,2}}{3}
 \int_{|\vect k|<\Lambda}\frac{\dd^3k}{(2\pi)^3}=\frac{\Lambda^3\vect d^{\,2}}{18\pi^2}.
\end{equation*}
Note that $H_{\rm pol}$ and the term linear in $\vect d$ in
Eq.~\eqref{eq:dipham} arise from the same shift of the field
momentum. The modes retained in the dipole coupling thus fix
the cutoff in $H_{\rm pol}$. The limit $\Lambda\to\infty$ is
outside the dipole approximation.

\subsection{System--environment Hamiltonian}
\label{sec:photonSE}

Let us now take the internal degrees of freedom of the atom
as the system and the transverse radiation field as the
environment. Equation~\eqref{eq:dipham} then reads
\begin{equation}
 H=\HS+\HE+\HI,
\label{eq:HSEqed}
\end{equation}
where $\HS$, $\HE$, and $\HI$ are the Hamiltonians of the
system, the environment, and their interaction,
respectively. Here and in the following we omit the identity
operators for brevity.

As seen from Eq.~\eqref{eq:polmodes}, $H_{\rm pol}$ depends
only on the atomic dipole. We thus have
\begin{equation}
 \HS=H_{\rm at}+H_{\rm pol}.
\label{eq:photonS}
\end{equation}
The environment Hamiltonian is simply the free radiation
Hamiltonian given by Eq.~\eqref{eq:Hradmodes},
\begin{equation}
 \HE=\sum_\ell\omega_\ell
 \left(a_\ell^\dagger a_\ell+\frac12\right).
\label{eq:photonE}
\end{equation}
For simplicity, the cutoff $\Lambda$ on the mode sum
will be implicit hereafter.

By using the mode expansion of the displacement field in
Eq.~\eqref{eq:Dmodes_explicit}, we have for the last term of
Eq.~\eqref{eq:dipham}
\begin{equation*}
\begin{aligned}
 \HI
 &=-\vect d\cdot\vect D_{T,\Lambda}(\vect R)\\
 &=-\ii\sum_\ell
 \sqrt{\frac{\omega_\ell}{2\mathcal V}}\,
 (\vect d\cdot\vect\epsilon_\ell)\big[
 a_\ell\ee^{\ii\vect k\cdot\vect R}
 -a_\ell^\dagger\ee^{-\ii\vect k\cdot\vect R}
 \big].
\end{aligned}
\end{equation*}
With the nuclear position $\vect R$ fixed,
$\ee^{\ii\vect k\cdot\vect R}$ is simply a $c$-number. The
atomic and field operators can thus be separated as
\begin{equation}
 \HI=\sum_\ell S_\ell\otimes B_\ell,
\label{eq:photonSE}
\end{equation}
where
\begin{subequations}
\label{eq:photonSBop}
\begin{align}
 S_\ell&=\vect d\cdot\vect\epsilon_\ell,
 \label{eq:photonSop}\\
 B_\ell&=-\ii\sqrt{\frac{\omega_\ell}{2\mathcal V}}\,
 \big(a_\ell\ee^{\ii\vect k\cdot\vect R}
 -a_\ell^\dagger\ee^{-\ii\vect k\cdot\vect R}\big).
 \label{eq:photonBop}
\end{align}
\end{subequations}
Here, both $S_\ell$ and $B_\ell$ are Hermitian. The former
is the component of the atomic dipole along the polarization
of mode $\ell$ and the latter involves only this photon
mode.

One may ask whether the above Hamiltonian is of the
Caldeira--Leggett form~\cite{CL}. To see this, let us first
make a change of phase for each photon mode,
\begin{equation}
 c_\ell=\ii\ee^{\ii\vect k\cdot\vect R}a_\ell.
\label{eq:photonphase}
\end{equation}
It is readily verified that
$[c_\ell,c_{\ell'}^\dagger]=\delta_{\ell\ell'}$ and
$c_\ell^\dagger c_\ell=a_\ell^\dagger a_\ell$. The
environment Hamiltonian thus remains unchanged, while
Eq.~\eqref{eq:photonBop} reads
\begin{equation*}
 B_\ell=-\sqrt{\frac{\omega_\ell}{2\mathcal V}}\,
 (c_\ell+c_\ell^\dagger).
\end{equation*}
Introducing the coordinate and momentum operators
of each harmonic oscillator,
\begin{equation*}
 x_\ell=\frac{1}{\sqrt{2\omega_\ell}}
 (c_\ell+c_\ell^\dagger),\qquad
 p_\ell=-\ii\sqrt{\frac{\omega_\ell}{2}}
 (c_\ell-c_\ell^\dagger),
\end{equation*}
we have $[x_\ell,p_{\ell'}]=\ii\delta_{\ell\ell'}$
and
\begin{equation}
 \HE=\frac12\sum_\ell
 \big(p_\ell^2+\omega_\ell^2x_\ell^2\big).
\label{eq:photonExp}
\end{equation}
In terms of $x_\ell$, the environment operator
$B_\ell$ reads
\begin{equation*}
 B_\ell=-\frac{\omega_\ell}{\sqrt{\mathcal V}}x_\ell.
\end{equation*}
Defining the coupling vector
\begin{equation*}
 \vect C_\ell\equiv
 \frac{\omega_\ell}{\sqrt{\mathcal V}}
 \vect\epsilon_\ell,
\end{equation*}
we can rewrite Eq.~\eqref{eq:photonSE} as
\begin{equation}
 \HI=-\sum_\ell
 (\vect C_\ell\cdot\vect d)\otimes x_\ell.
\label{eq:photonIxp}
\end{equation}
The electric dipole is thus coupled linearly to the
oscillator coordinates.

On the other hand, with the same coupling vectors, we have
for the polarization energy in Eq.~\eqref{eq:polmodes}
\begin{equation}
 H_{\rm pol}
 =\frac1{2\mathcal V}\sum_\ell
 (\vect d\cdot\vect\epsilon_\ell)^2
 =\sum_\ell
 \frac{(\vect C_\ell\cdot\vect d)^2}{2\omega_\ell^2}.
\label{eq:photoncounter}
\end{equation}
Combining Eqs.~\eqref{eq:photonExp},
\eqref{eq:photonIxp}, and \eqref{eq:photoncounter},
we obtain
\begin{equation*}
\thinmuskip=2.5mu\medmuskip=3mu\thickmuskip=4mu
 H=H_{\rm at}
 +\sum_\ell\bigg[
 \frac{p_\ell^2}{2}+\frac{\omega_\ell^2x_\ell^2}{2}
 -(\vect C_\ell\cdot\vect d)x_\ell
 +\frac{(\vect C_\ell\cdot\vect d)^2}{2\omega_\ell^2}
 \bigg].
\end{equation*}
Completing the square with respect to $x_\ell$ gives
\begin{equation}
 H=H_{\rm at}+\frac12\sum_\ell\left[
 p_\ell^2+\omega_\ell^2
 \left(x_\ell-\frac{\vect C_\ell\cdot\vect d}
 {\omega_\ell^2}\right)^2
 \right].
\label{eq:CL}
\end{equation}
Equation~\eqref{eq:CL} is of the Caldeira--Leggett form,
with the three dipole components as the system coordinates.
The counterterm is just the polarization energy, whose
coefficient is fixed by the coupling vectors $\vect C_\ell$
in Eq.~\eqref{eq:photonIxp}.

We further consider the case where only two atomic levels
are involved. Let $\ket g$ and $\ket e$ be two eigenstates
of $\HS$ with energies $E_g$ and $E_e$, respectively, and
denote $\omega_0=E_e-E_g>0$. The projection onto the
two-level subspace reads
\begin{equation*}
 P_2=\ket g\bra g+\ket e\bra e.
\end{equation*}
Choosing $(E_e+E_g)/2$ as the energy origin, we obtain
the two-level system Hamiltonian
\begin{equation}
 \HS^{(2)}=\frac{\omega_0}{2}s_z,
\label{eq:qedtwolevel}
\end{equation}
where $s_z=\ket e\bra e-\ket g\bra g$. Note that $E_g$ and
$E_e$ already include $H_{\rm pol}$. In projecting the
polarization energy, one should keep the product of the two
dipole operators intact. In fact, by inserting
$I=P_2+(I-P_2)$ between them, we have
\begin{equation*}
 P_2d_i d_jP_2=(P_2d_iP_2)(P_2d_jP_2)+P_2d_i(I-P_2)d_jP_2.
\end{equation*}
The last term involves the dipole matrix elements connecting
the two levels to the other atomic states. This term would
be missed if one replaced $\vect d$ by $P_2\vect dP_2$ in
the square in Eq.~\eqref{eq:CL} prior to the
projection~\cite{DeBernardis2018,Stokes2019}.

Suppose that $\ket g$ and $\ket e$ have opposite
parities. Since the electric dipole operator is odd
under spatial inversion, its diagonal matrix elements
vanish, i.e.,
\begin{equation*}
 \bra g\vect d\ket g=\bra e\vect d\ket e=0.
\end{equation*}
Introducing the raising and lowering operators
$s_+=\ket e\bra g$ and $s_-=\ket g\bra e$, we have
\begin{equation*}
 P_2\vect dP_2=\vect d_{eg}s_++\vect d_{ge}s_-,
\end{equation*}
where $\vect d_{eg}=\bra e\vect d\ket g$ and
$\vect d_{ge}=\vect d_{eg}^*$.
The projected system operator in
Eq.~\eqref{eq:photonSop} is therefore
\begin{equation*}
 S_\ell^{(2)}
 =(\vect d_{eg}\cdot\vect\epsilon_\ell)s_+
 +(\vect d_{ge}\cdot\vect\epsilon_\ell)s_-.
\end{equation*}
Consequently, the interaction Hamiltonian reads
\begin{equation}
 \HI^{(2)}=\sum_\ell S_\ell^{(2)}\otimes B_\ell.
\label{eq:photonItwo}
\end{equation}

In particular, when the transition dipole moment
$\vect d_{eg}$ can be chosen real, we have
\begin{equation*}
 S_\ell^{(2)}
 =(\vect d_{eg}\cdot\vect\epsilon_\ell)s_x,
\end{equation*}
with $s_x=s_++s_-$. In this case, all the photon modes are
coupled to the same system operator $s_x$. Denoting
\begin{equation*}
 g_\ell\equiv-\sqrt{\frac{\omega_\ell}{2\mathcal V}}\,
 \vect d_{eg}\cdot\vect\epsilon_\ell,
\end{equation*}
we finally arrive at the spin--boson Hamiltonian
\begin{equation}
\thinmuskip=2.5mu\medmuskip=3mu\thickmuskip=4mu
 H^{(2)}=\frac{\omega_0}{2}s_z
 +\sum_\ell\omega_\ell c_\ell^\dagger c_\ell
 +s_x\otimes\sum_\ell g_\ell
 (c_\ell+c_\ell^\dagger),
\label{eq:spinboson}
\end{equation}
where we have omitted the constant zero-point energy. Here
we have retained both the rotating terms $s_+c_\ell$ and
$s_-c_\ell^\dagger$ and the counter-rotating terms
$s_+c_\ell^\dagger$ and $s_-c_\ell$. No rotating-wave
approximation is involved.

\section{Electroweak open quantum systems}
\label{sec:ew}
Besides emitting a photon, an excited atom may emit a
neutrino--antineutrino pair via the weak interaction. Since
the atomic transition energy is much smaller than the mass
of either a $W$ or a $Z$ boson, the $W$ and $Z$ bosons
involved are virtual. We shall first derive their masses and
couplings and then eliminate the massive fields to obtain
the atom--neutrino interaction.

\subsection{Electroweak fields}
\label{sec:currents}

Let us start with the electron. Its two chiral components
carry the same electric charge and hence have the same
coupling to the electromagnetic field. Their couplings to
the weak fields, however, are
different~\cite{Glashow1961,Weinberg1967,Salam1968,PDG2024}.
To specify the chirality, we introduce
\begin{equation*}
 \gamma^5=\ii\gamma^0\gamma^1\gamma^2\gamma^3.
\end{equation*}
It follows from the anticommutation relations of the Dirac
matrices that $(\gamma^5)^2=I_4$ and
$\{\gamma^5,\gamma^\mu\}=0$. The eigenstates of $\gamma^5$
with eigenvalues $-1$ and $+1$ are said to be left- and
right-handed, respectively. The corresponding projection
operators are
\begin{equation}
 P_L=\frac{I_4-\gamma^5}{2},\qquad
 P_R=\frac{I_4+\gamma^5}{2}.
\label{eq:chirality}
\end{equation}
Since $P_L+P_R=I_4$ and $P_LP_R=0$, any Dirac field $f$
can be written as $f=f_L+f_R$, with $f_L=P_Lf$ and
$f_R=P_Rf$. For later use, we also note that
$P_L\gamma^0=\gamma^0 P_R$. Thus the Dirac adjoints are
\begin{equation}
 \bar f_L=f^\dagger P_L\gamma^0=\bar f P_R,\qquad
 \bar f_R=\bar f P_L.
\label{eq:chiraladj}
\end{equation}

How does the above decomposition differ from that in
Sec.~\ref{sec:pauli}? Consider an electron at rest. In the
Dirac representation, we have
\begin{equation}
 \gamma^5=\begin{pmatrix}0&I_2\\I_2&0\end{pmatrix},
 \qquad u=\begin{pmatrix}\varphi\\0\end{pmatrix}.
\label{eq:gamma5D}
\end{equation}
Applying Eq.~\eqref{eq:chirality} to $u$, we obtain
\begin{equation*}
 P_Lu=\frac12\begin{pmatrix}\varphi\\-\varphi\end{pmatrix},
 \qquad
 P_Ru=\frac12\begin{pmatrix}\varphi\\\varphi\end{pmatrix}.
\end{equation*}
Although the lower two components of $u$ vanish for an
electron at rest, its left- and right-handed components have
equal norms. Both thus enter the weak current even in the
nonrelativistic limit.

The left-handed electron and its corresponding neutrino form
a weak isospin doublet, denoted by $L_e=(\nu_{eL},e_L)^T$.
The weak isospin operators act on the two entries of this
column. For example,
\begin{equation*}
 \tau^a=\frac{\sigma^a}{2},\qquad
 \tau^3 L_e=\frac12\begin{pmatrix}\nu_{eL}\\-e_L\end{pmatrix}.
\end{equation*}
Here, the Pauli matrices act on the neutrino and electron
labels, each entry in the column being itself a spinor. Of
the three operators, $\tau^3$ is diagonal, while $\tau^1$
and $\tau^2$ mix the two entries. The right-handed electron
$e_R$ is a weak isospin singlet, for which all three
$\tau^a$ vanish.

\begin{table}[tb]
\caption{Weak isospin representations, hypercharges, and electric
charges for one generation of fermions and the Higgs doublet.
Here $\ell$ denotes a charged lepton and $\nu_\ell$ its neutrino.
}
\label{tab:charges}
\begin{ruledtabular}
\begin{tabular}{lccc}
Field & $SU(2)_L$ & $Y$ & $Q$\\
$L_\ell=(\nu_{\ell L},\ell_L)^T$ & doublet & $-1/2$ & $(0,-1)$\\
$\ell_R$ & singlet & $-1$ & $-1$\\
$Q_L=(u_L,d_L)^T$ & doublet & $1/6$ & $(2/3,-1/3)$\\
$u_R$ & singlet & $2/3$ & $2/3$\\
$d_R$ & singlet & $-1/3$ & $-1/3$\\
$\Phi=(\phi^+,\phi^0)^T$ & doublet & $1/2$ & $(1,0)$
\end{tabular}
\end{ruledtabular}
\end{table}

The rotations in the weak isospin space form the group
$SU(2)_L$. Besides, a field $f$ with weak hypercharge $Y_f$
undergoes a local phase transformation
$f(x)\to\ee^{\ii Y_f\theta(x)}f(x)$ under $U(1)_Y$. The two
members of a doublet acquire the same phase. The electroweak
gauge group is thus $SU(2)_L\times U(1)_Y$. In analogy with
Sec.~\ref{sec:QEDham}, we introduce the covariant derivative
\begin{equation}
 D_\mu=\partial_\mu+\ii gW_\mu^a\tau^a+\ii g'B_\mu Y .
\label{eq:covariant}
\end{equation}
Here, $W_\mu^a$ ($a=1,2,3$) are the fields coupled to the
three weak isospin operators, with $g$ being the coupling
constant. The field $B_\mu$ is coupled to $Y$ with coupling
constant $g'$. Summation over $a$ in
Eq.~\eqref{eq:covariant} is understood. In units of $e$, the
electric charge in our convention reads
\begin{equation}
 Q=T^3+Y,
\label{eq:QTY}
\end{equation}
where $T^3$ is the eigenvalue of $\tau^3$. For $L_e$,
we have $Y=-1/2$. The upper and lower entries therefore
have charges $1/2-1/2=0$ and $-1/2-1/2=-1$, respectively.
For $e_R$ we have $T^3=0$ and $Y=-1$, so that the two
chiral components of the electron indeed carry the same
charge. The corresponding quantum numbers for the other
fields are given in Table~\ref{tab:charges}.

The field strengths can be inferred from the commutator of
two covariant derivatives. In fact, on acting on a field
$f$, we have
$[\partial_\mu,W_\nu^a]f=(\partial_\mu W_\nu^a)f$ for the
derivative terms. For the terms quadratic in the fields, we
further use $[\tau^a,\tau^b]=\ii\epsilon^{abc}\tau^c$ and
$[\tau^a,Y]=0$. It follows that
\begin{equation*}
 [D_\mu,D_\nu]=\ii g\tau^aW_{\mu\nu}^a+\ii g'Y B_{\mu\nu},
\end{equation*}
where
\begin{equation}
\begin{aligned}
 W_{\mu\nu}^a&=\partial_\mu W_\nu^a-\partial_\nu W_\mu^a
               -g\epsilon^{abc}W_\mu^bW_\nu^c,\\
 B_{\mu\nu}&=\partial_\mu B_\nu-\partial_\nu B_\mu.
\end{aligned}
\label{eq:fieldstrength}
\end{equation}
The minus sign in the last term of $W_{\mu\nu}^a$ follows
from the factor $(\ii g)^2$ in the commutator. This term
gives rise to interactions among the vector fields.

Let us next see how the electron mass enters the electroweak
theory. For $\psi_e=e_L+e_R$, we have from
Eq.~\eqref{eq:chiraladj}
\begin{equation*}
 \bar\psi_e\psi_e=\bar e_L e_R+\bar e_R e_L.
\end{equation*}
Under a weak isospin rotation, $e_L$ mixes with $\nu_{eL}$,
whereas $e_R$ remains unchanged. Consequently,
$\bar e_L e_R$ is not invariant under this rotation. With
the scalar doublet $\Phi=(\phi^+,\phi^0)^T$ in
Table~\ref{tab:charges}, one can form the invariant product
\begin{equation}
 \bar L_e\Phi e_R=(\bar\nu_{eL}\phi^++\bar e_L\phi^0)e_R.
\label{eq:eyuk}
\end{equation}
To verify this, note that under a weak isospin rotation $U$,
$\bar L_e\Phi$ transforms into $\bar L_e U^\dagger U\Phi$.
On the other hand, under $U(1)_Y$, the phase acquired by
$\bar L_e$ is opposite to that acquired by $L_e$. The three
phase factors in Eq.~\eqref{eq:eyuk} thus cancel, since
$-Y_{L_e}+Y_\Phi+Y_{e_R}=1/2+1/2-1=0$. As will be seen
below, the electron mass arises from the nonvanishing vacuum
expectation value of $\phi^0$.

For the weak interaction of the nucleus, we shall also need
the up and down quarks, $u$ and $d$, in protons and
neutrons. As shown in Table~\ref{tab:charges}, their
left-handed components form a doublet $Q_L=(u_L,d_L)^T$,
while $u_R$ and $d_R$ are singlets. In analogy with
Eq.~\eqref{eq:eyuk}, consider $\bar Q_L X q_R$, where
$q=u,d$ and $X$ is a scalar doublet. Under $U(1)_Y$, we have
\begin{equation*}
 \bar Q_L X q_R\longrightarrow
 \ee^{\ii(-Y_{Q_L}+Y_X+Y_{q_R})\theta(x)}
 \bar Q_L X q_R.
\end{equation*}
For the above product to be invariant for arbitrary
$\theta(x)$, we must have $
 -Y_{Q_L}+Y_X+Y_{q_R}=0$, i.e.,
the sum of the hypercharges vanishes. This is the
requirement of hypercharge conservation. For the down quark,
$Y_{Q_L}=1/6$ and $Y_{d_R}=-1/3$ give
$
 Y_X=Y_{Q_L}-Y_{d_R}=1/6+1/3=1/2$. One can thus use the
same $\Phi$ as for the charged lepton. For the up quark,
however, we have $Y_{u_R}=2/3$, giving
$
 Y_X=Y_{Q_L}-Y_{u_R}=1/6-2/3=-1/2$. A doublet of the
required hypercharge can be obtained by taking the complex
conjugate of $\Phi$ and multiplying it by $\ii\sigma^2$,
i.e.,
\begin{equation*}
 \widetilde\Phi\equiv\ii\sigma^2\Phi^*
 =\begin{pmatrix}
 0&1\\
 -1&0
 \end{pmatrix}
 \begin{pmatrix}
 (\phi^+)^*\\
 (\phi^0)^*
 \end{pmatrix}
 =\begin{pmatrix}
 (\phi^0)^*\\
 -(\phi^+)^*
 \end{pmatrix}.
\end{equation*}
Here, complex conjugation changes the sign of the
hypercharge. The factor $\ii\sigma^2$ ensures that
$\widetilde\Phi$ transforms in the same manner as $\Phi$
under a weak isospin rotation.\footnote{For any
$U\in SU(2)$, we have $\ii\sigma^2U^*=U\ii\sigma^2$.
Therefore, $\Phi\to U\Phi$ implies
$\widetilde\Phi\to U\widetilde\Phi$.}

We thus obtain, for one generation of fermions, the
following Yukawa interactions,
\begin{equation}
\thinmuskip=2.5mu\medmuskip=3mu\thickmuskip=4mu
 \Lcal_Y=-y_\ell\bar L_\ell\Phi\ell_R
 -y_d\bar Q_L\Phi d_R
 -y_u\bar Q_L\widetilde\Phi u_R+\hc
\label{eq:yukawa}
\end{equation}
Here, $\hc$ denotes the Hermitian conjugate of the three
terms. The dimensionless coupling constants $y_\ell$, $y_d$,
and $y_u$ are not specified by the gauge symmetry. As will
be seen below, they determine the masses of the charged
lepton, the down quark, and the up quark, respectively, upon
symmetry breaking.

Including the kinetic terms of the fermions and
the gauge and scalar fields, we obtain
\begin{equation}
\thinmuskip=2mu\medmuskip=2mu\thickmuskip=3mu
\begin{aligned}
 \Lcal_{\rm EW}={}&-\frac14W^a_{\mu\nu}W^{a\mu\nu}
                   -\frac14 B_{\mu\nu}B^{\mu\nu}\\
&+\sum_\zeta\bar\zeta\ii\slashed D\zeta+\Lcal_Y
 +(D_\mu\Phi)^\dagger D^\mu\Phi-V(\Phi).
\end{aligned}
\label{eq:Lew}
\end{equation}
The summation runs over $\zeta=L_\ell,\ell_R,Q_L,u_R,d_R$,
including all generations and quark colors.\footnote{There
are three colors for each quark. The electroweak fields
carry no color. The two quark fields in each bilinear thus
have the same color index.} Note that the two fields in
$\bar\zeta\ii\slashed D\zeta$ belong to the same generation,
while in $\Lcal_Y$ the left- and right-handed fields may
belong to different generations. As an illustration, denote
the generation indices by $a,b$ and the color index by $c$.
The down-quark term then reads
\begin{equation*}
 -\sum_{a,b=1}^3\sum_{c=1}^3
 (y_d)_{ab}\bar Q_{aL}^{c}\Phi d_{bR}^{c}.
\end{equation*}
Thus $y_d$, $y_u$, and $y_\ell$ are all $3\times3$ matrices.
In Eq.~\eqref{eq:yukawa} we have written out the
one-generation case only, with the summation over quark
colors understood.

We take the scalar potential to be
\begin{equation}
 V(\Phi)=-\mu_H^2\Phi^\dagger\Phi
                     +\lambda_H(\Phi^\dagger\Phi)^2.
\label{eq:Voriginal}
\end{equation}
For $\mu_H^2,\lambda_H>0$ this is the Mexican hat
potential.

\subsection{Symmetry breaking}
By noting the minus sign of the quadratic term in
Eq.~\eqref{eq:Voriginal}, we see that $\Phi=0$ is unstable.
In terms of $r_\Phi=\Phi^\dagger\Phi$, the minimum of the
potential is determined by
\begin{equation*}
 \frac{\dd V}{\dd r_\Phi}=-\mu_H^2+2\lambda_H r_\Phi=0
 \quad\Longrightarrow\quad
 r_\Phi=\frac{\mu_H^2}{2\lambda_H}.
\end{equation*}
All the doublets of the above magnitude give the same
minimum. We choose the vacuum expectation value along the
neutral component and denote $v=\mu_H/\sqrt{\lambda_H}$. We
then have
\begin{equation}
 \Phi_0=\frac1{\sqrt2}\begin{pmatrix}0\\v\end{pmatrix}.
\label{eq:vev}
\end{equation}
A rotation generated by either $\tau^1$ or $\tau^2$ changes
the upper entry of $\Phi_0$, whereas that generated by
$\tau^3$ changes the phase of the lower entry. For the
latter we have $T^3=-1/2$ and $Y=1/2$. The phase change due
to the weak isospin rotation can thus be canceled by that
due to the hypercharge transformation. In fact,
$(\tau^3+Y)\Phi_0=0$. The vacuum is therefore invariant
under the electromagnetic gauge transformation. This is the
spontaneous breaking of the electroweak symmetry,
\begin{equation*}
 SU(2)_L\times U(1)_Y\longrightarrow U(1)_{\rm em}.
\end{equation*}

To proceed, let us write the four real degrees of freedom of
the doublet in terms of the change $h$ in its magnitude and
the three angles $\xi^a/v$ specifying its orientation,
\begin{equation}
 \Phi(x)=\exp\Big[\ii\xi^a(x)\sigma^a/v\Big]
       \frac1{\sqrt2}\begin{pmatrix}0\\v+h(x)\end{pmatrix}.
\label{eq:higgsparam}
\end{equation}
Since the exponential is unitary,
$\Phi^\dagger\Phi=(v+h)^2/2$ is independent of the three
angles. Substituting into Eq.~\eqref{eq:Voriginal} and using
$\mu_H^2=\lambda_Hv^2$, we obtain
\begin{equation*}
 V(h)=V_0+\frac12m_h^2h^2+\lambda_Hvh^3
                  +\frac{\lambda_H}{4}h^4,
\end{equation*}
where $V_0=-\lambda_Hv^4/4$. The term linear in $h$ vanishes
since we have expanded the potential about its minimum. With
the kinetic term of $h$ being
$\partial_\mu h\,\partial^\mu h/2$, the squared mass of the
Higgs particle is given by the curvature of the potential at
the minimum, i.e.,
\begin{equation*}
 m_h^2=\left.\frac{\dd^2 V}{\dd h^2}\right|_{h=0}
 =2\lambda_Hv^2=2\mu_H^2>0.
\end{equation*}
We omit the constant $V_0$ in the following.

Let us next consider the masses of the vector fields. For
this purpose, we set $\Phi=\Phi_0$ in the last line of
Eq.~\eqref{eq:Lew}. Note that although
$\partial_\mu\Phi_0=0$, the two terms involving the gauge
fields in $D_\mu$ still act on $\Phi_0$. With
$\tau^a=\sigma^a/2$ and $Y=1/2$, we have
\begin{equation*}
 D_\mu\Phi_0=\frac{\ii v}{2\sqrt2}
 \begin{pmatrix}g(W_\mu^1-\ii W_\mu^2)\\-gW_\mu^3+g'B_\mu\end{pmatrix}.
\end{equation*}
The mass terms are given by
$\Lcal_{\rm mass}=
(D_\mu\Phi_0)^\dagger D^\mu\Phi_0$, which
reads explicitly
\begin{equation}
\begin{aligned}
 \Lcal_{\rm mass}={}&\frac{g^2v^2}{8}(W_\mu^1W^{1\mu}+W_\mu^2W^{2\mu})\\
 &+\frac{v^2}{8}(gW_\mu^3-g'B_\mu)(gW^{3\mu}-g'B^\mu).
\end{aligned}
\label{eq:massquad}
\end{equation}
Writing the neutral part as
$\tfrac12(W_\mu^3,B_\mu)M_0^2(W^{3\mu},B^\mu)^T$,
we identify the squared mass matrix
\begin{equation*}
 M_0^2=\frac{v^2}{4}
             \begin{pmatrix}g^2&-gg'\\-gg'&g'^2\end{pmatrix}.
\end{equation*}
Its characteristic polynomial is
\begin{equation*}
 \det(M_0^2-\lambda I_2)
 =\lambda\left[\lambda-\frac{v^2}{4}(g^2+g'^2)\right],
\end{equation*}
where $\lambda$ is a squared mass. The eigenvectors
corresponding to 0 and $(g^2+g'^2)v^2/4$ are proportional to
$(g',g)^T$ and $(g,-g')^T$, respectively. In normalizing
these two vectors, it is convenient to introduce the weak
mixing angle $\theta_{\rm W}$. Denoting
$\sW=\sin\theta_{\rm W}$ and $\cW=\cos\theta_{\rm W}$, we
have
\begin{equation*}
 \sW=\frac{g'}{\sqrt{g^2+g'^2}},\qquad
 \cW=\frac{g}{\sqrt{g^2+g'^2}}.
\end{equation*}
The projections of $(W_\mu^3,B_\mu)^T$ onto the two
normalized eigenvectors give the photon and the $Z$ field.
On the other hand, $W_\mu^1$ and $W_\mu^2$ are of the same
mass and can be combined into two fields of definite charges
$+e$ and $-e$. The physical vector fields thus read
\begin{equation}
\begin{aligned}
 A_\mu&=\sW W_\mu^3+\cW B_\mu,\\
 Z_\mu&=\cW W_\mu^3-\sW B_\mu,\\
 W_\mu^\pm&=(W_\mu^1\mp\ii W_\mu^2)/\sqrt2.
\end{aligned}
\label{eq:mixing}
\end{equation}
In particular, $W_\mu^-=(W_\mu^+)^\dagger$. Substituting
$gW_\mu^3-g'B_\mu=\sqrt{g^2+g'^2}\,Z_\mu$ and
$W_\mu^1W^{1\mu}+W_\mu^2W^{2\mu}=2W_\mu^+W^{-\mu}$
into Eq.~\eqref{eq:massquad}, we obtain
\begin{equation*}
 \Lcal_{\rm mass}=m_W^2W_\mu^+W^{-\mu}
                      +\frac12m_Z^2Z_\mu Z^\mu,
\end{equation*}
with
\begin{equation}
 m_W=\frac{gv}{2},\quad m_Z=\frac{v\sqrt{g^2+g'^2}}{2},
 \quad m_A=0.
\label{eq:masses}
\end{equation}
In particular, $m_W=m_Z\cW$ at tree level. Note that $A_\mu$
is absent from the mass term. In Sec.~\ref{sec:vertices} we
shall further verify that the coupling of $A_\mu$ to the
fermions is just that in QED.

So far we have considered the variation of the magnitude of
$\Phi$. What becomes of the three angular variables? To see
this, let us expand Eq.~\eqref{eq:higgsparam} to first
order,
\begin{equation*}
 \Phi=\frac1{\sqrt2}
 \begin{pmatrix}\ii\xi^1+\xi^2\\v+h-\ii\xi^3\end{pmatrix}
 +\cdots .
\end{equation*}
To the same order, $D_\mu\Phi$ is the sum of $D_\mu\Phi_0$
and the ordinary derivative of the fluctuation. Introducing
\begin{align*} K_\mu^a&=\partial_\mu\xi^a+m_WW_\mu^a, \quad(a=1,2),
\\
 K_\mu^3&=\partial_\mu\xi^3+m_ZZ_\mu,
\end{align*}
we obtain
\begin{equation*}
 D_\mu\Phi=\frac1{\sqrt2}
 \begin{pmatrix}
 \ii K_\mu^1+K_\mu^2\\
 \partial_\mu h-\ii K_\mu^3
 \end{pmatrix}.
\end{equation*}
The cross terms between the real and imaginary parts cancel
in the squared norm. To quadratic order,
\begin{equation*}
 (D_\mu\Phi)^\dagger D^\mu\Phi
 =\frac12\partial_\mu h\partial^\mu h
 +\frac12\sum_{a=1}^3 K_\mu^a K^{a\mu}.
\end{equation*}
Consider, for instance, the last term in the summation.
Denoting $Z'_\mu=Z_\mu+\partial_\mu\xi^3/m_Z$, we have
\begin{equation*}
 \tfrac12 K_\mu^3 K^{3\mu}=\tfrac12 m_Z^2 Z'_\mu Z'^{\mu}.
\end{equation*}

We still need to examine the effect of replacing $Z_\mu$ by
$Z'_\mu$ in the kinetic term of the $Z$ field. To quadratic
order, $Z_\mu$ enters this term only via
$\partial_\mu Z_\nu-\partial_\nu Z_\mu$. By noting that the
two partial derivatives commute, we have
\begin{equation*}
 \partial_\mu Z'_\nu-\partial_\nu Z'_\mu
 =\partial_\mu Z_\nu-\partial_\nu Z_\mu.
\end{equation*}
Thus the kinetic term remains unchanged, and the
quadratic Lagrangian depends on $Z_\mu$ and $\xi^3$
only through $Z'_\mu$. The same argument applies to
$W_\mu^1$ and $W_\mu^2$.

So far we have considered the field shifts to first order.
More generally, the angular variables can be removed by a
local gauge transformation with the inverse of the $SU(2)_L$
matrix in Eq.~\eqref{eq:higgsparam}. In this gauge, usually
called the unitary gauge, $\Phi=(0,v+h)^T/\sqrt2$. The three
angular degrees of freedom provide the longitudinal
polarizations of $W^+$, $W^-$, and $Z$. The photon still has
two transverse polarizations, and we are left with one
scalar field $h$. This is the Higgs
mechanism~\cite{Englert1964,Higgs1964,Kibble1967}.

\subsection{Coupling of the physical fields to matter}
\label{sec:vertices}

We are now in a position to express the fermion part of
Eq.~\eqref{eq:Lew} in terms of the physical fields. The
couplings to $A_\mu$, $Z_\mu$, and $W_\mu^\pm$ are
determined by the covariant derivative, while the fermion
masses and the couplings to $h$ originate from the Yukawa
interactions. Let us first consider the two neutral vector
fields.

Inverting the first two relations in
Eq.~\eqref{eq:mixing} gives $W_\mu^3=\sW A_\mu+\cW Z_\mu$
and $B_\mu=\cW A_\mu-\sW Z_\mu$. For a component
with $\tau^3$ eigenvalue $T^3$ and hypercharge $Y$, the
neutral fields enter the covariant derivative in the
combination
\begin{equation*}
\begin{aligned}
 gT^3W_\mu^3+g'YB_\mu
 ={}&(g\sW T^3+g'\cW Y)A_\mu\\
 &+(g\cW T^3-g'\sW Y)Z_\mu.
\end{aligned}
\end{equation*}
By definition of the weak mixing angle, $g\sW=g'\cW$. The
coefficient of $A_\mu$ is thus $g\sW(T^3+Y)=g\sW Q$, with
$Q$ being the electric charge in units of $e$. Comparing
with the covariant derivative in Sec.~\ref{sec:QEDham}, we
have
\begin{equation}
 e=g\sW=g'\cW.
\label{eq:ewcharge}
\end{equation}
For the coefficient of $Z_\mu$, we use $Y=Q-T^3$ to obtain
\begin{equation*}
\thinmuskip=2mu\medmuskip=2mu\thickmuskip=3mu
 g\cW T^3-g'\sW Y
 =\frac{g}{\cW}(\cW^2T^3-\sW^2Y)
 =\frac{g}{\cW}(T^3-\sW^2 Q).
\end{equation*}
Keeping only the neutral fields in the covariant
derivative, we thus have
\begin{equation*}
 D_\mu^{\rm neutral}
 =\partial_\mu+\ii e Q A_\mu
 +\ii\frac{g}{\cW}(T^3-\sW^2 Q)Z_\mu.
\end{equation*}

Take the electron as an example. Both $e_L$ and $e_R$ carry
the same electric charge $Q_e=-1$ and hence have the same
coupling to $A_\mu$. For the $Z$ field, on the other hand,
we have from Table~\ref{tab:charges}
\begin{equation*}
 T^3-\sW^2 Q_e=
 \begin{cases}
 -1/2+\sW^2,&\text{for }e_L,\\
 \sW^2,&\text{for }e_R.
 \end{cases}
\end{equation*}
For the nonrelativistic expansion in Sec.~\ref{sec:pauli},
we need to express both couplings in terms of the Dirac
field $\psi_e=e_L+e_R$.

The same consideration applies to any charged lepton or
quark. For a particle of charge $eQ_f$, let $f=f_L+f_R$ be
its Dirac field and $T_3^f$ the eigenvalue of $\tau^3$ for
$f_L$. For the singlet $f_R$ we have $\tau^3 f_R=0$.

The photon contribution to the fermion kinetic term
in Eq.~\eqref{eq:Lew} is
\begin{equation*}
 \Lcal_{A,f}=-eQ_f A_\mu
 (\bar f_L\gamma^\mu f_L+\bar f_R\gamma^\mu f_R).
\end{equation*}
Here the minus sign comes from the two factors of $\ii$ in
$\ii\slashed D$. By using Eq.~\eqref{eq:chiraladj} and the
relation $P_R\gamma^\mu=\gamma^\mu P_L$, we obtain
\begin{equation*}
 \bar f_L\gamma^\mu f_L
 =\bar f P_R\gamma^\mu P_L f
 =\bar f\gamma^\mu P_L f.
\end{equation*}
Similarly, $\bar f_R\gamma^\mu f_R=\bar f\gamma^\mu P_R f$.
Since $P_L+P_R=I_4$, the two contributions add up to
\begin{equation*}
 \Lcal_{A,f}=-eQ_f A_\mu\bar f\gamma^\mu f,
\end{equation*}
which is precisely the electromagnetic interaction
obtained in Sec.~\ref{sec:QEDham}.

For the $Z$ field the coefficients of the two
chiral currents differ. We have
\begin{equation*}
\begin{aligned}
 \Lcal_{Z,f}={}&-\frac{g}{\cW}Z_\mu
 (T_3^f-\sW^2 Q_f)\bar f_L\gamma^\mu f_L\\
 &+\frac{g}{\cW}Z_\mu\sW^2 Q_f\bar f_R\gamma^\mu f_R.
\end{aligned}
\end{equation*}
The two terms proportional to $Q_f$ can be combined as in
the case of the photon. The one proportional to $T_3^f$,
however, involves the left-handed field only. Consequently,
\begin{equation*}
 \Lcal_{Z,f}=-\frac{g}{\cW}Z_\mu
 \bar f\gamma^\mu(T_3^f P_L-\sW^2 Q_f)f.
\end{equation*}
Substituting $P_L=(I_4-\gamma^5)/2$, we find
\begin{equation*}
 T_3^f P_L-\sW^2 Q_f
 =\tfrac12\big[(T_3^f-2\sW^2 Q_f)-T_3^f\gamma^5\big].
\end{equation*}
Introducing the two coupling constants
\begin{equation}
 g_V^f=T_3^f-2Q_f\sW^2,\qquad g_A^f=T_3^f,
\label{eq:VA}
\end{equation}
we arrive at
\begin{equation*}
 \Lcal_{Z,f}=-\frac{g}{2\cW}Z_\mu
 \big(g_V^f\bar f\gamma^\mu f
 -g_A^f\bar f\gamma^\mu\gamma^5 f\big).
\end{equation*}
Here, $\bar f\gamma^\mu f$ and $\bar f\gamma^\mu\gamma^5 f$
are the vector and axial-vector currents, respectively. The
axial-vector current arises from the difference in the
couplings of the two chiral components to $Z_\mu$. For the
electron, $Q_e=-1$ and $T_3^e=-1/2$ give
\begin{equation*}
 g_V^e=-\tfrac12+2\sW^2,\qquad g_A^e=-\tfrac12.
\end{equation*}
We shall relate these currents to the electron number and
spin densities in Sec.~\ref{sec:matching}.

For the neutrino, we have $Q_\nu=0$ and $T_3^\nu=1/2$. There
is thus no coupling to the photon. By further noting
$g_V^\nu=g_A^\nu=1/2$, we obtain for the current coupled to
the $Z$ field
\begin{equation}
 \tfrac12\bar\nu\gamma^\mu(1-\gamma^5)\nu
 =\bar\nu\gamma^\mu P_L\nu
 =\bar\nu_L\gamma^\mu\nu_L.
\label{eq:nuchiral}
\end{equation}
Here we use four-component notation for the left-handed
neutrino field. Only this component occurs in
Table~\ref{tab:charges}.

Summing over the fermion species, including neutrinos
and all quark colors, we define the electromagnetic
and neutral weak currents by
\begin{equation}
\begin{aligned}
 j_{\rm em}^\mu&\equiv\sum_f Q_f\bar f\gamma^\mu f,\\
 j_Z^\mu&\equiv\sum_f\bar f\gamma^\mu
 (g_V^f-g_A^f\gamma^5)f.
\end{aligned}
\label{eq:currents}
\end{equation}
In the above notation, $e j_{\rm em}^\mu$ is just the
electromagnetic four-current $j^\mu$ in
Eq.~\eqref{eq:chargecurrent}. The coupling to $Z_\mu$ reads
$-\big[g/(2\cW)\big]j_Z^\mu Z_\mu$. Note that both the
electron and the neutrino contribute to $j_Z^\mu$. The two
particles can thus interact via the exchange of a $Z$ boson.

Let us next consider the charged fields $W_\mu^\pm$. The
corresponding term in the covariant derivative in
Eq.~\eqref{eq:covariant} is
$\ii g(W_\mu^1\tau^1+W_\mu^2\tau^2)$. Substituting the
explicit forms of $\tau^1$ and $\tau^2$ and making use of
the definition of $W_\mu^\pm$ in Eq.~\eqref{eq:mixing}, we
have
\begin{equation*}
 W_\mu^1\tau^1+W_\mu^2\tau^2
 =\frac1{\sqrt2}
 \begin{pmatrix}
 0&W_\mu^+\\
 W_\mu^-&0
 \end{pmatrix}.
\end{equation*}
The off-diagonal entries couple the two members of
a weak isospin doublet.
For example, acting on the lepton doublet
$L_e=(\nu_{eL},e_L)^T$, we obtain
\begin{equation*}
 (W_\mu^1\tau^1+W_\mu^2\tau^2)L_e
 =\frac1{\sqrt2}
 \begin{pmatrix}
 W_\mu^+e_L\\
 W_\mu^-\nu_{eL}
 \end{pmatrix}.
\end{equation*}
Multiplying from the left by $-g\bar L_e\gamma^\mu$,
we find the corresponding interaction Lagrangian density,
\begin{equation*}
\thinmuskip=2mu\medmuskip=2mu\thickmuskip=3mu
 \Lcal_{W,e}=-\frac{g}{\sqrt2}
 \big(W_\mu^+\bar\nu_{eL}\gamma^\mu e_L
 +W_\mu^-\bar e_L\gamma^\mu\nu_{eL}\big).
\end{equation*}
The two terms convert an electron into an electron neutrino
and vice versa. Exchange of a $W$ boson thus also
contributes to electron--neutrino scattering. We shall
consider both contributions in Sec.~\ref{sec:example}.

For the quark doublet $Q_L=(u_L,d_L)^T$, the same
calculation gives
\begin{equation*}
 \Lcal_{W,q}=-\frac{g}{\sqrt2}
 \big(W_\mu^+\bar u_L\gamma^\mu d_L+\hc\big).
\end{equation*}
When all three generations are involved, the partner of an
up-type quark in a doublet is in general a linear
combination of down-type quarks of definite mass. This can
be seen from the Yukawa interactions in
Eq.~\eqref{eq:yukawa}.

Let us first consider the electron mass. In the unitary
gauge, $\Phi=(0,v+h)^T/\sqrt2$. Equation~\eqref{eq:eyuk}
then gives
\begin{equation*}
 \bar L_e\Phi e_R=\frac{v+h}{\sqrt2}\bar e_L e_R.
\end{equation*}
Choosing the phase of $e_R$ such that $y_e$ is real
and nonnegative, we obtain
\begin{equation*}
\begin{aligned}
 -y_e\bar L_e\Phi e_R+\hc
 &=-\frac{y_e(v+h)}{\sqrt2}(\bar e_L e_R+\bar e_R e_L)\\
 &=-m_e\bar\psi_e\psi_e-\frac{m_e}{v}h\bar\psi_e\psi_e,
\end{aligned}
\end{equation*}
with $m_e=y_ev/\sqrt2$. The first term is the electron mass
term of Sec.~\ref{sec:qed} and the second gives the coupling
to the Higgs field. Both are determined by $y_e$.

For the quarks, we have in the unitary gauge
$\widetilde\Phi=(v+h,0)^T/\sqrt2$. Consequently,
\begin{equation*}
\begin{aligned}
 \bar Q_L\Phi d_R&=\frac{v+h}{\sqrt2}\bar d_L d_R,\\
 \bar Q_L\widetilde\Phi u_R&=\frac{v+h}{\sqrt2}\bar u_L u_R.
\end{aligned}
\end{equation*}
For a single generation, the quark masses are thus
given by $m_u=y_uv/\sqrt2$ and $m_d=y_dv/\sqrt2$,
in complete analogy with the electron mass.

For three generations, however, $y_u$ and $y_d$ are
in general complex $3\times3$ matrices. Accordingly,
the up- and down-type quark mass matrices are
\begin{equation*}
 M_u=\frac{v}{\sqrt2}y_u,\qquad
 M_d=\frac{v}{\sqrt2}y_d.
\end{equation*}
Denote the two types of quarks by $q=u,d$. For each type we
arrange the three left-handed fields in a column $q'_L$, and
similarly for $q'_R$. Here the primes refer to the fields in
Eq.~\eqref{eq:yukawa} prior to diagonalization of the mass
matrices. Omitting the color indices, we have
\begin{equation*}
 \Lcal_{\rm mass}^{q}
 =-\bar u'_L M_u u'_R-\bar d'_L M_d d'_R+\hc
\end{equation*}
We make the unitary transformations $q'_L=U_{qL}q_L$
and $q'_R=U_{qR}q_R$. In particular,
$\bar q'_L M_q q'_R=\bar q_L U_{qL}^\dagger M_q U_{qR}q_R$.
We choose the two matrices for each type of quark such
that
\begin{equation*}
\begin{aligned}
 U_{uL}^\dagger M_u U_{uR}&=\diag(m_u,m_c,m_t),\\
 U_{dL}^\dagger M_d U_{dR}&=\diag(m_d,m_s,m_b).
\end{aligned}
\end{equation*}
In the unprimed columns we have thus ordered the
quarks of definite mass as $(u,c,t)$ and $(d,s,b)$,
respectively.

For the neutral currents, the same unitary matrix
appears on both sides of $\gamma^\mu$. For example,
\begin{equation*}
 \bar u'_L\gamma^\mu u'_L
 =\bar u_L U_{uL}^\dagger\gamma^\mu U_{uL}u_L
 =\bar u_L\gamma^\mu u_L,
\end{equation*}
where we have used the fact that $U_{uL}$ acts on the
generation indices and hence commutes with $\gamma^\mu$. The
same holds for the other quark fields. Consequently, the
electromagnetic and neutral weak currents are still given by
Eq.~\eqref{eq:currents}.

For the charged current, however, the two unitary
matrices are in general different. We have
\begin{equation*}
 \bar u'_L\gamma^\mu d'_L
 =\bar u_L U_{uL}^\dagger\gamma^\mu U_{dL}d_L
 =\bar u_L\gamma^\mu Vd_L,
\end{equation*}
where
\begin{equation*}
 V\equiv U_{uL}^\dagger U_{dL}
\end{equation*}
is the Cabibbo--Kobayashi--Maskawa (CKM)
matrix~\cite{Cabibbo1963,Kobayashi1973}.\footnote{In the
one-generation case of Eq.~\eqref{eq:yukawa}, one can always
choose the phases of the quark fields such that $V=1$. For
three generations, the mixing is already contained in the
Yukawa matrices $y_u$ and $y_d$. It becomes explicit in the
charged current upon going over to the fields of definite
mass.} For instance, the first row of $V$ gives the
following contribution of the $u$ quark to the charged
current,
\begin{equation*}
 \bar u_L\gamma^\mu(V_{ud}d_L+V_{us}s_L+V_{ub}b_L).
\end{equation*}
Here the symbols $u_L$ and $d_L$ denote individual
quark fields.

The same procedure applies to the charged leptons. Since we
neglect neutrino masses, we may rotate the neutrinos in the
same way as the left-handed charged leptons. The two
rotations then cancel in the lepton current. Including all
three generations, we obtain
\begin{equation}
 j_C^\mu\equiv\sum_\ell\bar\nu_{\ell L}\gamma^\mu\ell_L
 +\sum_{r,s}\bar u_{rL}\gamma^\mu V_{rs}d_{sL}.
\label{eq:chargedcurrent}
\end{equation}
Here $\ell=e,\mu,\tau$, while $u_r$ and $d_s$ run over
$(u,c,t)$ and $(d,s,b)$, respectively. The sum over
quark colors is implicit.

It is worth noting that $v$ and $h$ enter each Yukawa term
in the combination $v+h$. The matrix multiplying $h$ is thus
the mass matrix divided by $v$. The two matrices are
diagonalized simultaneously, giving
\begin{equation}
 \Lcal_Y=-\sum_f m_f\bar f f-hJ_h,
 \qquad J_h=\sum_f\frac{m_f}{v}\bar f f,
\label{eq:fermionmass}
\end{equation}
where the sum runs over all charged fermions.
Table~\ref{tab:charges} contains no right-handed
neutrino, so there is no neutrino Yukawa term of
the form in Eq.~\eqref{eq:yukawa}. We also omit
higher-dimensional interactions that could generate
neutrino masses~\cite{Weinberg1979}. Thus $J_h$ has
no neutrino contribution in our approximation.

For later use, let us summarize the terms in
Eq.~\eqref{eq:Lew} needed in the following derivation. We
retain the QED coupling of Sec.~\ref{sec:QEDham} and
consider the exchange of one massive boson between two
fermion currents at tree level. For this purpose, we need
only the free fields and the couplings linear in the boson
fields. The interactions among the bosons are omitted.

In the unitary gauge, the Lagrangian density to this
order is
\begin{equation}
 \Lcal_{\rm EW}\simeq
 \Lcal_{\rm f}^{(0)}+\Lcal_{\rm bos}^{(0)}+\Lcal_{\rm lin}.
\label{eq:EWphysical}
\end{equation}
The free fermion part reads
\begin{equation}
 \Lcal_{\rm f}^{(0)}
 =\sum_f\bar f(\ii\slashed\partial-m_f)f
 +\sum_\alpha\bar\nu_{\alpha L}\ii\slashed\partial\nu_{\alpha L},
\label{eq:EWfermions}
\end{equation}
where the first sum runs over the charged fermions
and $\alpha=e,\mu,\tau$ labels the neutrino flavor.
The free boson part is
\begin{equation}
\begin{aligned}
 \Lcal_{\rm bos}^{(0)}={}&-\tfrac14 F_{\mu\nu}F^{\mu\nu}
 -\tfrac14 Z_{\mu\nu}Z^{\mu\nu}
 +\tfrac12 m_Z^2 Z_\mu Z^\mu\\
 &-\tfrac12 W_{\mu\nu}^+W^{-\mu\nu}
 +m_W^2 W_\mu^+W^{-\mu}\\
 &+\tfrac12\partial_\mu h\,\partial^\mu h
 -\tfrac12 m_h^2 h^2.
\end{aligned}
\label{eq:EWbosons}
\end{equation}
Here and below, $X_{\mu\nu}\equiv\partial_\mu X_\nu
-\partial_\nu X_\mu$ for $X=Z,W^\pm$. Only the derivative
terms of Eq.~\eqref{eq:fieldstrength} enter the free
Lagrangian. The factor $1/2$ in the kinetic term of $W^\pm$
accounts for the two real fields $W^1$ and $W^2$ in
Eq.~\eqref{eq:mixing}.

Finally, writing $\kappa_Z=g/(2\cW)$ and
$\kappa_W=g/\sqrt2$, we obtain the terms linear in the
boson fields,
\begin{equation}
\begin{aligned}
 \Lcal_{\rm lin}={}&-e A_\mu j_{\rm em}^\mu
 -\kappa_Z Z_\mu j_Z^\mu\\
 &-\kappa_W(W_\mu^+ j_C^\mu+\hc)-hJ_h.
\end{aligned}
\label{eq:Lintbroken}
\end{equation}
Here, $j_{\rm em}^\mu$ and $j_Z^\mu$ are given by
Eq.~\eqref{eq:currents}, $j_C^\mu$ by
Eq.~\eqref{eq:chargedcurrent}, and $J_h$ by
Eq.~\eqref{eq:fermionmass}. One may readily verify that
Eq.~\eqref{eq:EWphysical} reproduces the QED Lagrangian
density in Eq.~\eqref{eq:Lqed} when only the photon and
charged fermion fields are retained.

\subsection{Hamiltonian of the massive vector fields}
\label{sec:vectorH}

In Sec.~\ref{sec:QEDham}, variation of the scalar potential
gives Gauss's law, which determines the longitudinal
electric field. Here the time components of $Z_\mu$ and
$W_\mu^\pm$ likewise enter the Lagrangian without time
derivatives. Why does each massive vector field still have a
longitudinal mode after we eliminate its time component?

For convenience, we start with the three real fields $Z$,
$W^1$, and $W^2$. By Eq.~\eqref{eq:mixing}, we have
\begin{equation*}
 W_\mu^+ j_C^\mu+\hc=W_\mu^1 J_1^\mu+W_\mu^2 J_2^\mu,
\end{equation*}
where the two Hermitian currents are
\begin{equation*}
 J_1^\mu=\frac{j_C^\mu+j_C^{\mu\dagger}}{\sqrt2},\qquad
 J_2^\mu=\frac{j_C^\mu-j_C^{\mu\dagger}}{\ii\sqrt2}.
\end{equation*}
Similarly, the mass term $m_W^2 W_\mu^+W^{-\mu}$ is just the
sum of $m_W^2 W_\mu^a W^{a\mu}/2$ over $a=1,2$. The kinetic
term can be separated in the same manner.

For any one of the three fields, Eqs.~\eqref{eq:EWbosons}
and \eqref{eq:Lintbroken} now give the Proca Lagrangian
density
\begin{equation}
 \Lcal_X=-\frac14 X_{\mu\nu}X^{\mu\nu}
 +\frac{m_X^2}{2}X_\mu X^\mu-\kappa J^\mu X_\mu.
\label{eq:procalagr}
\end{equation}
Here $X^\mu=(X^0,\vect X)$ and $J^\mu=(J^0,\vect J)$.
For $X=Z$ we take $J^\mu=j_Z^\mu$ and $\kappa=\kappa_Z$.
For $X=W^a$ with $a=1,2$ we take $m_X=m_W$,
$J^\mu=J_a^\mu$, and $\kappa=\kappa_W$.
In each case $X_{\mu\nu}=\partial_\mu X_\nu-\partial_\nu X_\mu$.

As in the derivation of Eq.~\eqref{eq:Lqedcomponents},
we separate the time and spatial derivatives to obtain
\begin{equation*}
\begin{aligned}
 \Lcal_X={}&\frac12(\dot{\vect X}+\nabla X^0)^2
 -\frac12(\nabla\times\vect X)^2\\
 &+\frac{m_X^2}{2}[(X^0)^2-\vect X^2]
 -\kappa J^0 X^0+\kappa\vect J\cdot\vect X.
\end{aligned}
\end{equation*}
Since $\dot X^0$ is absent from $\Lcal_X$, the momentum
conjugate to $X^0$ vanishes. For the momentum conjugate to
$\vect X$ we have
\begin{equation*}
 \vect\Pi_X=\frac{\partial\Lcal_X}{\partial\dot{\vect X}}
 =\dot{\vect X}+\nabla X^0.
\end{equation*}
To evaluate $\vect\Pi_X\cdot\dot{\vect X}-\Lcal_X$, we
substitute $\dot{\vect X}=\vect\Pi_X-\nabla X^0$ and
integrate the term involving $\nabla X^0$ by parts, giving
\begin{equation*}
 -\int\dd^3x\,\vect\Pi_X\cdot\nabla X^0
 =\int\dd^3x\,X^0\nabla\cdot\vect\Pi_X.
\end{equation*}
Up to a spatial divergence, the Hamiltonian density is
\begin{equation*}
\thinmuskip=2.5mu\medmuskip=3mu\thickmuskip=4mu
\begin{aligned}
 \Hcal_X={}&\frac12\vect\Pi_X^2+\frac12(\nabla\times\vect X)^2
 +\frac{m_X^2}{2}[\vect X^2-(X^0)^2]\\
 &-\kappa\vect J\cdot\vect X
 +X^0(\nabla\cdot\vect\Pi_X+\kappa J^0).
\end{aligned}
\end{equation*}
At fixed $\vect X$ and $\vect\Pi_X$, the equation for $X^0$ is
\begin{equation*}
 \frac{\partial\Hcal_X}{\partial X^0}
 =-m_X^2 X^0+\nabla\cdot\vect\Pi_X+\kappa J^0=0 .
\end{equation*}
For $m_X>0$ the constraint fixes $X^0$,
\begin{equation}
 X^0=\frac{\nabla\cdot\vect\Pi_X+\kappa J^0}{m_X^2}.
\label{eq:constraintX}
\end{equation}
For comparison, let us set $m_X=0$ in the equation for
$X^0$. We then have $\nabla\cdot\vect\Pi_X=-\kappa J^0$,
which is just Gauss's law, with $\vect\Pi_X$ being the
negative of the electric field in the electromagnetic case.
For $m_X>0$, however, Eq.~\eqref{eq:constraintX} fixes $X^0$
for any given $\vect\Pi_X$. We are thus free to specify the
longitudinal component of the field momentum as well.

Substituting Eq.~\eqref{eq:constraintX} into $\Hcal_X$, we
see that the two terms involving $X^0$ add up to
$m_X^2(X^0)^2/2$. The resulting Hamiltonian density reads
\begin{equation}
\begin{aligned}
 \Hcal_{X,\rm red}={}&\frac12\vect\Pi_X^2
 +\frac12(\nabla\times\vect X)^2+\frac{m_X^2}{2}\vect X^2\\
 &+\frac{(\nabla\cdot\vect\Pi_X+\kappa J^0)^2}{2m_X^2}
 -\kappa\vect J\cdot\vect X.
\end{aligned}
\label{eq:ProcaH}
\end{equation}
To identify the terms involving the current, let us write
out the square in the second line,
\begin{equation*}
\begin{aligned}
 &\frac{(\nabla\cdot\vect\Pi_X+\kappa J^0)^2}{2m_X^2}\\
 &\quad=\frac{(\nabla\cdot\vect\Pi_X)^2}{2m_X^2}
 +\frac{\kappa J^0}{m_X^2}\nabla\cdot\vect\Pi_X
 +\frac{\kappa^2(J^0)^2}{2m_X^2}.
\end{aligned}
\end{equation*}
The first term is part of the free field Hamiltonian density
$\Hcal_X^{(0)}$, as can be seen by setting $J^\mu=0$ in
Eq.~\eqref{eq:ProcaH}. In the second term we recognize the
time component of the free field,
$X_{\rm free}^0=\nabla\cdot\vect\Pi_X/m_X^2$. This term,
together with $-\kappa\vect J\cdot\vect X$, gives rise to
the linear coupling. We thus have
\begin{equation}
 \Hcal_{X,\rm red}=\Hcal_X^{(0)}
 +\kappa J^\mu X_{{\rm free},\mu}
 +\frac{\kappa^2}{2m_X^2}(J^0)^2,
\label{eq:Procacontact}
\end{equation}
where $X_{\rm free}^\mu=(X_{\rm free}^0,\vect X)$ at the
time under consideration. The last term, being a product of
two densities at the same point, is called a contact
interaction. Note that the full solution of
Eq.~\eqref{eq:constraintX} reads
$X^0=X_{\rm free}^0+\kappa J^0/m_X^2$. The contribution due
to the source is already included in the contact term. Thus,
in the linear coupling in Eq.~\eqref{eq:Procacontact}, it is
$X_{\rm free}^0$ that enters.

We proceed to quantize the free field. With $X^0$
eliminated, we have three independent canonical coordinates,
with the equal-time commutation relations
\begin{equation*}
 [(\vect X)_i(\vect x),\Pi_{X,j}(\vect y)]
 =\ii\delta_{ij}\delta^{(3)}(\vect x-\vect y).
\end{equation*}
Note the occurrence of $\delta_{ij}$ here in place of the
transverse projector in Eq.~\eqref{eq:fieldcomm}.

Let us integrate $\Hcal_X^{(0)}$ over space and consider a
normalized real Fourier mode of wave vector $\vect k$, with
$k=|\vect k|>0$. We decompose $\vect X$ and $\vect\Pi_X$
into their transverse and longitudinal components with
respect to $\vect k$. For either transverse component the
divergence vanishes, while the curl gives a contribution
$k^2X_T^2/2$ to the energy. For the longitudinal component
the curl vanishes, while
$(\nabla\cdot\vect\Pi_X)^2/(2m_X^2)$ contributes
$k^2\Pi_L^2/(2m_X^2)$. Denoting $\omega=\sqrt{k^2+m_X^2}$,
we have, respectively,
\begin{subequations}
\begin{align}
 H_T&=\tfrac12\Pi_T^2+\tfrac12\omega^2 X_T^2,\\
 H_L&=\frac{\omega^2}{2m_X^2}\Pi_L^2+\frac{m_X^2}{2}X_L^2 .
 \label{eq:longosc}
\end{align}
\end{subequations}
For the longitudinal mode, introduce $x_L=m_X X_L/\omega$
and $p_L=\omega\Pi_L/m_X$. It is readily verified that
$[x_L,p_L]=[X_L,\Pi_L]=\ii$, the two scale factors canceling
each other. Equation~\eqref{eq:longosc} then reads
\begin{equation*}
 H_L=\tfrac12 p_L^2+\tfrac12\omega^2 x_L^2.
\end{equation*}
The two transverse modes and the longitudinal mode thus have
the same frequency $\omega_{Xk}=\sqrt{k^2+m_X^2}$.

To express the free field in Eq.~\eqref{eq:Procacontact} in
terms of the creation and annihilation operators of the
above oscillators, we need the three polarization vectors.
In the absence of the current we have from
Eq.~\eqref{eq:procalagr}
\begin{equation*}
 \partial_\nu X^{\nu\mu}+m_X^2 X^\mu=0.
\end{equation*}
Taking the divergence and noting that
$\partial_\mu\partial_\nu X^{\nu\mu}=0$ by antisymmetry, we
obtain $m_X^2\partial_\mu X^\mu=0$. Since $m_X\ne0$, we have
\begin{equation*}
 \partial_\mu X^\mu=0,\qquad (\Box+m_X^2)X^\mu=0.
\end{equation*}
For a plane wave with $k^\mu=(\omega_{Xk},\vect k)$,
the condition $\partial_\mu X^\mu=0$ requires
$k_\mu\epsilon_X^{(\lambda)\mu}=0$. We normalize the
three polarization vectors such that
$\epsilon_{X,\mu}^{(\lambda)}\epsilon_X^{(\lambda')\mu *}
=-\delta_{\lambda\lambda'}$.

For $k>0$, two choices are
$\epsilon_T^\mu=(0,\vect\epsilon_{\vect k\lambda})$ with
$\lambda=1,2$. The third is
\begin{equation*}
 \epsilon_L^\mu=\frac1{m_X}(k,\omega_{Xk}\widehat{\vect k}).
\end{equation*}
One may readily verify that $k_\mu\epsilon_L^\mu=0$ and
$\epsilon_{L\mu}\epsilon_L^\mu=(k^2-\omega_{Xk}^2)/m_X^2=-1$.
The factor $\omega_{Xk}/m_X$ in the spatial part is just the
one relating $X_L$ to $x_L$. For $\vect k=0$ one can choose
any three orthonormal spatial vectors. Summing over the
polarizations, we obtain
\begin{equation*}
 \sum_{\lambda=1}^3\epsilon_{X,\mu}^{(\lambda)}
 \epsilon_{X,\nu}^{(\lambda)*}
 =-g_{\mu\nu}+\frac{k_\mu k_\nu}{m_X^2}.
\end{equation*}
This is the counterpart of Eq.~\eqref{eq:transproj} for the
massive vector field. In the same normalization volume
$\mathcal V$ as in Sec.~\ref{sec:dipole}, the mode expansion
reads
\begin{equation}
 X_{{\rm free},\mu}(x)=\sum_{\vect k,\lambda}
 \frac{\epsilon_{X,\mu}^{(\lambda)}c_{X,\vect k\lambda}
                \ee^{-\ii k\cdot x}+\hc}
 {\sqrt{2\mathcal V\omega_{Xk}}}.
\label{eq:massiveexp}
\end{equation}
The $c_{X,\vect k\lambda}$ obey the same bosonic commutation
relations as the photon annihilation operators.

Consider, for instance, the expansion of $W^+$ in terms of
the two real fields in Eq.~\eqref{eq:mixing}. For given
$\vect k$ and $\lambda$, let $c_1$ and $c_2$ be the
annihilation operators for $W^1$ and $W^2$, respectively.
Choosing the same polarization vectors for the two fields,
we denote
\begin{equation*}
 w_\pm=\frac{c_1\mp\ii c_2}{\sqrt2}.
\end{equation*}
It follows that the positive-frequency part of $W^+$
involves $w_+$, while the negative-frequency part involves
$(c_1^\dagger-\ii c_2^\dagger)/\sqrt2=w_-^\dagger$. In other
words, the field $W^+$ annihilates a $W^+$ boson or creates
a $W^-$ boson.

For the scalar field, the momentum conjugate to $h$ is
$\Pi_h=\dot h$. Equation~\eqref{eq:EWbosons} gives
\begin{equation*}
 \Hcal_h^{(0)}=\tfrac12\big[\Pi_h^2+(\nabla h)^2+m_h^2h^2\big].
\end{equation*}
For the scalar field, there is only one mode of frequency
$\omega_{hk}=\sqrt{k^2+m_h^2}$ for each wave vector
$\vect k$. Denoting the corresponding annihilation operator
by $b^h_{\vect k}$, we have
\begin{equation*}
 h(x)=\sum_{\vect k}
 \frac{b^h_{\vect k}\ee^{-\ii k\cdot x}+\hc}
 {\sqrt{2\omega_{hk}\mathcal V}},
 \qquad k^0=\omega_{hk}.
\end{equation*}
Writing
$z_{\vect k\lambda}=c_{Z,\vect k\lambda}$, we obtain,
up to a constant,
\begin{equation}
\begin{aligned}
 H_{\rm bos}^{(0)}={}&H_{\rm rad}
 +\sum_{\vect k}\omega_{hk}b_{\vect k}^{h\dagger}b_{\vect k}^h\\
 &+\sum_{\vect k,\lambda}\omega_{Zk}
 z_{\vect k\lambda}^\dagger z_{\vect k\lambda}\\
 &+\sum_{\vect k,\lambda}\sum_{s=\pm}\omega_{Wk}
 w_{s,\vect k\lambda}^\dagger w_{s,\vect k\lambda}.
\end{aligned}
\label{eq:bosons}
\end{equation}
Here $H_{\rm rad}$ is the transverse radiation energy
of Sec.~\ref{sec:QEDham}, and $\lambda=1,2,3$ in
the two sums over massive vector bosons.

Let us now include the currents. For the term linear in $X$
in Eq.~\eqref{eq:Procacontact}, we combine $W^1$ and $W^2$
into $W^\pm$ again. For the electromagnetic field we
eliminate the scalar potential as in Sec.~\ref{sec:QEDham}.
The term $-hJ_h$, being independent of the time derivatives,
contributes $+hJ_h$ to the Hamiltonian density. Collecting
the linear couplings, we obtain
\begin{equation}
\begin{aligned}
 H_{\rm lin}={}&\int\dd^3x\,
 \big(-e\vect j_{\rm em}\cdot\vect A_T+\kappa_Z j_Z^\mu Z_\mu\big)\\
 &+\int\dd^3x\,
 \big[\kappa_W(W_\mu^+ j_C^\mu+\hc)+hJ_h\big].
\end{aligned}
\label{eq:HlinearEW}
\end{equation}
In this equation $Z_\mu$ and $W_\mu^\pm$ denote the
free fields of Eq.~\eqref{eq:massiveexp} and their
charged combinations, all evaluated at the same time.

On the other hand, by the definitions of $J_1^\mu$ and
$J_2^\mu$, we have
$(J_1^0)^2+(J_2^0)^2=\{j_C^0,j_C^{0\dagger}\}$. The
summation of the last term of Eq.~\eqref{eq:Procacontact}
over the three real fields thus gives
\begin{equation}
\thinmuskip=1.5mu\medmuskip=1.5mu\thickmuskip=2mu
 H_{\rm contact}=\int\dd^3x\left[
 \frac{\kappa_Z^2}{2m_Z^2}(j_Z^0)^2
 +\frac{\kappa_W^2}{2m_W^2}\{j_C^0,j_C^{0\dagger}\}\right].
\label{eq:EWcontact}
\end{equation}
Here and in the following, products of currents at the same
point are understood to be regularized. We retain the terms
involving four fermion fields only. With the contractions at
the same point omitted, the two terms in the anticommutator
give equal contributions.

Let $H_{\rm f}^{(0)}$ be the free fermion Hamiltonian
following from Eq.~\eqref{eq:EWfermions}. The Hamiltonian
corresponding to Eq.~\eqref{eq:EWphysical} is therefore
\begin{equation}
 H=H_{\rm f}^{(0)}+H_C+H_{\rm bos}^{(0)}
 +H_{\rm lin}+H_{\rm contact}.
\label{eq:EWcanonical}
\end{equation}
Here, $H_C$ is the Coulomb energy associated with the charge
density $\rho_c=e j_{\rm em}^0$. So far we have eliminated
the scalar potential and the time components of the massive
vector fields. The three polarizations of each massive
vector field are all retained.

\subsection{Weak interactions at low energies}
\label{sec:matching}

For an atomic transition of frequency $\omega_0$, the
radiation field contains modes of the same frequency. For
the $Z$ field, on the other hand, even the lowest mode has
an energy $m_Z\gg\omega_0$. The same consideration applies
to $W^\pm$ and $h$. We thus retain the photon modes and
eliminate the massive fields, including all their
polarizations.

For this purpose we return to Eq.~\eqref{eq:EWphysical},
where the time and spatial components enter on an equal
footing. At tree level, we solve the field equations with
the currents as sources. Substituting the solutions back
into the Lagrangian density gives the interaction between
the currents. Take the $Z$ field as an example.

Varying Eq.~\eqref{eq:procalagr} with $X=Z$ gives
\begin{equation*}
 \partial_\nu Z^{\nu\mu}+m_Z^2Z^\mu=\kappa_Z j_Z^\mu.
\end{equation*}
Denote by $k^\mu$ the four-momentum transferred between the
currents. Here, $k^0$ is the energy transferred and can be
much smaller than the frequency $\omega_{Zk}$ of the free
mode. For a Fourier component proportional to
$\ee^{-\ii k\cdot x}$, we have, by using
$\partial_\nu Z^{\nu\mu}=\Box Z^\mu-\partial^\mu\partial_\nu Z^\nu$
and $\partial_\mu\to-\ii k_\mu$,
\begin{equation*}
 (m_Z^2-k\cdot k)Z^\mu+k^\mu k_\nu Z^\nu=\kappa_Z j_Z^\mu .
\end{equation*}
Contracting both sides with $k_\mu$, we see that the second
term just cancels the one proportional to $k\cdot k$. We
have
\begin{equation*}
 m_Z^2 k_\mu Z^\mu=\kappa_Z k_\mu j_Z^\mu.
\end{equation*}
Substituting $k_\nu Z^\nu=\kappa_Z k_\nu j_Z^\nu/m_Z^2$
back into the field equation, we obtain
\begin{equation}
 Z^\mu(k)=\frac{\kappa_Z}{m_Z^2-k\cdot k}
 \left(j_Z^\mu(k)-\frac{k^\mu k_\nu j_Z^\nu(k)}{m_Z^2}\right).
\label{eq:Zresponse}
\end{equation}
Writing $Q_{\rm tr}=\max(|k^0|,|\vect k|)$, we expand
Eq.~\eqref{eq:Zresponse} for $Q_{\rm tr}\ll m_Z$,
\begin{equation*}
 Z^\mu(k)=\frac{\kappa_Z}{m_Z^2}\left[
 j_Z^\mu+\frac{(k\cdot k)j_Z^\mu-k^\mu k_\nu j_Z^\nu}{m_Z^2}
 +\cdots\right].
\end{equation*}
The first correction is of second order in the transferred
momentum. To the lowest order the coefficient of $j_Z^\mu$
is independent of $k^\mu$. Transforming back to coordinate
space, we obtain
\begin{equation}
 Z^\mu(x)\simeq\frac{\kappa_Z}{m_Z^2}j_Z^\mu(x).
\label{eq:localZ}
\end{equation}
That is, $Z^\mu$ at $x$ is determined by the current at the
same point to this order~\cite{Appelquist1975}. Note that
the above derivation does not require $k_\mu j_Z^\mu=0$.

To the same order we may omit the derivative term in the
$Z$ Lagrangian density, so that
\begin{equation*}
 \Lcal_Z\simeq\frac12m_Z^2Z_\mu Z^\mu-\kappa_Zj_Z^\mu Z_\mu .
\end{equation*}
Here the mass term and the coupling to the current are of
the same order. Substituting Eq.~\eqref{eq:localZ} into both
terms, we have
\begin{equation}
 \Lcal_{\rm eff}^Z=
 \left(\frac12-1\right)\frac{\kappa_Z^2}{m_Z^2}j_Z^\mu j_{Z,\mu}
 =-\frac{\kappa_Z^2}{2m_Z^2}j_Z^\mu j_{Z,\mu}.
\label{eq:Zmatch}
\end{equation}
For $W^\pm$, the corresponding terms in
Eqs.~\eqref{eq:EWbosons} and \eqref{eq:Lintbroken}
involve two conjugate currents,
\begin{equation*}
 \Lcal_W\simeq m_W^2W_\mu^+W^{-\mu}
             -\kappa_W(j_C^\mu W_\mu^++j_C^{\mu\dagger}W_\mu^-).
\end{equation*}
Varying $W_\mu^+$ and $W_\mu^-$ independently is
equivalent to varying the two real fields $W_\mu^1$
and $W_\mu^2$. We obtain
\begin{equation*}
 W_\mu^-\simeq\frac{\kappa_W}{m_W^2}j_{C,\mu},\qquad
 W_\mu^+\simeq\frac{\kappa_W}{m_W^2}j_{C,\mu}^\dagger.
\end{equation*}
For the mass term we obtain
$\kappa_W^2 j_C^\mu j_{C,\mu}^\dagger/m_W^2$. Each of the
two source terms gives the same contribution with the
opposite sign. Adding up the three terms, we have
\begin{equation}
 \Lcal_{\rm eff}^W=-\frac{\kappa_W^2}{m_W^2}
                                  j_C^\mu j_{C,\mu}^\dagger.
\label{eq:Wmatch}
\end{equation}
For the Higgs field, the corresponding expression is
$\Lcal_h\simeq-m_h^2h^2/2-hJ_h$. The field equation
$-m_h^2 h-J_h=0$ gives $h=-J_h/m_h^2$, and hence
\begin{equation}
 \Lcal_{\rm eff}^h=\left(-\frac12+1\right)\frac{J_h^2}{m_h^2}
                  =\frac{J_h^2}{2m_h^2}.
\label{eq:hmatch}
\end{equation}
The relative sign in Eqs.~\eqref{eq:Zmatch} and
\eqref{eq:hmatch} follows from the signs of the vector
and scalar mass terms in Eq.~\eqref{eq:EWbosons}.

For later use, we express the strength of the weak
interaction in terms of the Fermi constant $\GF$. To the
order considered here, i.e., in the absence of radiative
corrections, we have
\begin{equation}
 \frac{\GF}{\sqrt2}=\frac{g^2}{8m_W^2}=\frac1{2v^2}.
\label{eq:GF}
\end{equation}
Using $m_Z=m_W/\cW$ and the two coupling constants in
Eq.~\eqref{eq:Lintbroken}, we find
\begin{equation*}
 \frac{\kappa_Z^2}{2m_Z^2}=\frac{\GF}{\sqrt2},\qquad
 \frac{\kappa_W^2}{m_W^2}=\frac{4\GF}{\sqrt2}.
\end{equation*}
Since no time derivatives are involved in the above three
effective interactions, their contribution to the
Hamiltonian density is simply $-\Lcal_{\rm eff}$. We thus
obtain from Eqs.~\eqref{eq:Zmatch}, \eqref{eq:Wmatch}, and
\eqref{eq:hmatch}
\begin{equation}
 \Hcal_{\rm weak}^{\rm eff}
 =\frac{\GF}{\sqrt2}
 \big(j_Z^\mu j_{Z,\mu}+4j_C^\mu j_{C,\mu}^\dagger\big)
 -\frac{J_h^2}{2m_h^2}.
\label{eq:Heffweak}
\end{equation}
Equation~\eqref{eq:Heffweak} holds for
$Q_{\rm tr}\ll m_W,m_Z,m_h$. The factor of 4 in the second
term is due to our definition of $j_C^\mu$ in
Eq.~\eqref{eq:chargedcurrent}. In fact, each of the two
currents involves $P_L=(I_4-\gamma^5)/2$. With $1-\gamma^5$
in place of $P_L$ in both currents, one recovers the usual
coefficient $\GF/\sqrt2$.

Where does the contact interaction in
Eq.~\eqref{eq:EWcontact} enter the above result? Consider,
for simplicity, a static and spatially uniform source. The
derivative terms in Eq.~\eqref{eq:ProcaH} vanish for the
field produced by such a source. The contribution of the
charge density is $\kappa^2(J^0)^2/(2m_X^2)$. For the
spatial current, we complete the square and obtain
\begin{equation*}
 \frac{m_X^2}{2}\vect X^2-\kappa\vect J\cdot\vect X
 =\frac{m_X^2}{2}\left(\vect X-\frac{\kappa\vect J}{m_X^2}\right)^2
 -\frac{\kappa^2}{2m_X^2}\vect J^{\,2}.
\end{equation*}
At the stationary value $\vect X=\kappa\vect J/m_X^2$, the
first term on the right-hand side vanishes. The second term,
together with the contribution from $X^0$, gives
\begin{equation*}
 \frac{\kappa^2}{2m_X^2}[(J^0)^2-\vect J^{\,2}]
 =\frac{\kappa^2}{2m_X^2}J^\mu J_\mu .
\end{equation*}
Setting $m_X=m_Z$ and $\kappa=\kappa_Z$, we recover just the
neutral-current term in Eq.~\eqref{eq:Heffweak}. The same
argument applies to $W^1$ and $W^2$. Consequently,
$H_{\rm contact}$ has already been taken into account in the
effective interaction.

Including the remaining photon and fermion terms, we arrive
at the low-energy form of Eq.~\eqref{eq:EWcanonical},
\begin{equation}
 H_{\rm low}=H_{\rm QED}+\sum_\alpha H_{\nu_\alpha}^{(0)}
 +\int\dd^3x\,\Hcal_{\rm weak}^{\rm eff}.
\label{eq:EWlow}
\end{equation}
Here, $H_{\rm QED}$ is given in
Eq.~\eqref{eq:qedcanonical_m}, and $H_{\nu_\alpha}^{(0)}$ is
the free Hamiltonian of the neutrinos and antineutrinos of
flavor $\alpha$. It should be noted that
Eq.~\eqref{eq:EWlow} gives the electroweak part of the
Hamiltonian. In its application to an atom, the nucleus is
taken as a bound state. The strong interaction responsible
for the nuclear binding enters implicitly via the nuclear
matrix elements of the quark currents. In the following, we
consider in turn the electron, nuclear, and neutrino
currents.

For the electron, denote
$j_{V,e}^\mu=\bar\psi_e\gamma^\mu\psi_e$ and
$j_{A,e}^\mu=\bar\psi_e\gamma^\mu\gamma^5\psi_e$. The
electron contribution to the neutral current in
Eq.~\eqref{eq:currents} then reads
$j_{Z,e}^\mu=g_V^e j_{V,e}^\mu-g_A^e j_{A,e}^\mu$. Following
Sec.~\ref{sec:pauli}, we write the particle part of the
electron field as
\begin{equation*}
 \psi_e=\ee^{-\ii m_e t}\begin{pmatrix}\varphi\\\chi\end{pmatrix},
 \qquad \chi\simeq\frac{\vect\sigma\cdot\vect\pi}{2m_e}\varphi,
\end{equation*}
with $\vect\pi=-\ii\nabla+e\vect A_T$ in the Coulomb gauge.
To first order in the electron velocity, we can replace
$\varphi$ by the normalized two-component field $\eta_e$. By
using the Dirac matrices in Sec.~\ref{sec:pauli} and
Eq.~\eqref{eq:gamma5D}, we have
\begin{equation*}
 \alpha^i\gamma^5=
 \begin{pmatrix}\sigma^i&0\\0&\sigma^i\end{pmatrix}.
\end{equation*}

The time component of the vector current and the spatial
components of the axial current are diagonal in the upper
and lower spinors. In fact,
\begin{equation*}
 j_{V,e}^0=\varphi^\dagger\varphi+\chi^\dagger\chi,\qquad
 j_{A,e}^i=\varphi^\dagger\sigma^i\varphi
 +\chi^\dagger\sigma^i\chi.
\end{equation*}
Since the terms involving $\chi^\dagger\chi$ and
$\chi^\dagger\sigma^i\chi$ are of second order in the
velocity, we are left, to the lowest order, with the
electron number density and twice the spin density,
respectively. Here we denote
\begin{equation*}
 n_e=\eta_e^\dagger\eta_e,\qquad
 \vect S_e=\tfrac12\eta_e^\dagger\vect\sigma\eta_e.
\end{equation*}
According to Eq.~\eqref{eq:currents}, the electronic part
of the neutral weak current is then
\begin{equation}
 j_{Z,e}^0\simeq g_V^e n_e,\qquad
 \vect j_{Z,e}\simeq-2g_A^e\vect S_e .
\label{eq:NRcurrents}
\end{equation}
The minus sign in the spatial current follows from the
axial coupling $-g_A^e\gamma^5$. In the sector with $N_e$
electrons, the same argument as for the charge density
in Sec.~\ref{sec:qed} gives
\begin{equation}
\begin{aligned}
 n_e(\vect x)&=\sum_a\delta^{(3)}(\vect x-\vect r_a),\\
 \vect S_e(\vect x)&=\frac12\sum_a\vect\sigma_a
                     \delta^{(3)}(\vect x-\vect r_a).
\end{aligned}
\label{eq:atomicdensities}
\end{equation}
At zero momentum transfer, the integral of the number
density gives $\int\dd^3x\,n_e(\vect x)=N_e$. For a given
atom this is a constant, and hence its matrix element
between any two orthogonal states vanishes.

For the discussion of atomic transitions we shall therefore
also need the terms of first order in the electron velocity.
These occur in the spatial components of the vector current
and the time component of the axial current, i.e.,
\begin{equation*}
 j_{V,e}^i=\varphi^\dagger\sigma^i\chi+
 \chi^\dagger\sigma^i\varphi,\qquad
 j_{A,e}^0=\varphi^\dagger\chi+
 \chi^\dagger\varphi .
\end{equation*}
Inserting Eq.~\eqref{eq:smallchi} in the first of these
equations gives
\begin{equation*}
 j_{V,e}^i\simeq\frac{1}{2m_e}\big[
 \eta_e^\dagger\sigma^i\sigma^j\pi_j\eta_e
 +(\pi_j\eta_e)^\dagger\sigma^j\sigma^i\eta_e\big].
\end{equation*}
The part proportional to $\delta_{ij}$ gives the convection
current. In the part proportional to $\ii\epsilon^{ijk}$,
the two terms involving $\vect A_T$ cancel each other. In
fact,
\begin{equation*}
 \eta_e^\dagger\sigma^k\pi_j\eta_e-(\pi_j\eta_e)^\dagger\sigma^k\eta_e
 =-\ii\partial_j(\eta_e^\dagger\sigma^k\eta_e).
\end{equation*}
Applying the same expansion to the axial charge, we obtain
\begin{equation}
\begin{aligned}
 j_{V,e}^i
 &\simeq\frac{\eta_e^\dagger\pi_i\eta_e+(\pi_i\eta_e)^\dagger\eta_e}{2m_e}
 +\frac{\epsilon^{ijk}}{2m_e}
       \partial_j(\eta_e^\dagger\sigma^k\eta_e),\\
 j_{A,e}^0
 &\simeq\frac{\eta_e^\dagger\vect\sigma\cdot\vect\pi\eta_e
       +(\vect\sigma\cdot\vect\pi\eta_e)^\dagger\eta_e}{2m_e}.
\end{aligned}
\label{eq:velocitycurrents}
\end{equation}
For a localized state the spatial integral of the derivative
of the spin density vanishes. The integrated convection
current, on the other hand, can have a nonvanishing matrix
element between two different atomic states.

Let us next consider the nuclear matrix elements of the
quark currents. At zero momentum transfer, the vector
charges can be inferred directly from the quark contents of
the proton and the neutron. By Eq.~\eqref{eq:VA} and
Table~\ref{tab:charges}, we have for the up and down quarks,
respectively,
\begin{equation*}
 g_V^u=\tfrac12-\tfrac43\sW^2,\qquad
 g_V^d=-\tfrac12+\tfrac23\sW^2.
\end{equation*}
The integrated vector charge is the sum of the net quark
numbers of the individual flavors, weighted by the
corresponding $g_V^f$. For a proton the net numbers of up
and down quarks are two and one, respectively, and for a
neutron the two numbers are interchanged. We thus have
\begin{equation*}
 g_V^p=2g_V^u+g_V^d=\tfrac12-2\sW^2,\qquad
 g_V^n=g_V^u+2g_V^d=-\tfrac12.
\end{equation*}
For $|\vect k|R_N\ll1$, with $R_N$ being the nuclear radius,
the phase factors for the individual nucleons are the same
to the lowest order. The nuclear vector charges thus add up
coherently~\cite{Freedman1974}. For a nucleus located at
$\vect R$ with $N_p$ protons and $N_n$ neutrons, the vector
charge density reads
\begin{equation*}
 j_{Z,N}^0(\vect x)\big|_{\rm vector}
 \simeq (g_V^pN_p+g_V^nN_n)\delta^{(3)}(\vect x-\vect R).
\end{equation*}
Note that $|\vect k|R_N\ll1$ does not necessarily imply
$|\vect k|a_{\rm at}\ll1$, since the nuclear radius is much
smaller than the atomic radius. At zero momentum transfer we
have, for the neutral-current vector charge of a neutral
atom at tree level,
\begin{equation}
 g_V^e N_e+g_V^p N_p+g_V^n N_n=-\tfrac12 N_n ,
\label{eq:neutralcharge}
\end{equation}
where $N_p=N_e$. Here the contributions from the electrons
and protons cancel each other since $g_V^e=-g_V^p$. For
finite momentum transfer, one has to consider their
different spatial distributions. For a nucleus with spin,
the axial current further requires input from nuclear theory
or experiment.

We are left with the free neutrino Hamiltonian and the
neutrino current. Let us express both in terms of the
neutrino and antineutrino mode operators, omitting for the
moment the flavor index $\alpha$. As in
Sec.~\ref{sec:vertices}, the neutrino masses are neglected.
This approximation applies when the individual neutrino
energies are large compared with their masses and breaks
down near the threshold for pair emission. Flavor
oscillations are beyond the scope of the present discussion.

Denote by $b_{\vect p}^\nu$ and $d_{\vect p}^\nu$ the
annihilation operators for a neutrino and an antineutrino of
momentum $\vect p$, respectively. In the massless limit the
left-handed field annihilates a neutrino of negative
helicity and creates an antineutrino of positive helicity.
The nonvanishing anticommutation relations read
\begin{equation*}
 \{b_{\vect p}^{\nu},b_{\vect q}^{\nu\dagger}\}
 =\{d_{\vect p}^{\nu},d_{\vect q}^{\nu\dagger}\}
 =\delta_{\vect p\vect q}.
\end{equation*}
We omit the zero mode and write $p^\mu=(|\vect p|,\vect p)$.
We denote the left-handed spinors multiplying the positive-
and negative-frequency parts of the field by $u_{\vect p}$
and $v_{\vect p}$, respectively. With
$u_{\vect p}^\dagger u_{\vect p}=v_{\vect p}^\dagger v_{\vect p}=1$,
the free field in the same volume $\mathcal V$ as in
Sec.~\ref{sec:dipole} reads
\begin{equation}
 \nu_L(x)=\frac1{\sqrt{\mathcal V}}\sum_{\vect p}
 \big(u_{\vect p}b^\nu_{\vect p}\ee^{-\ii p\cdot x}
 +v_{\vect p}d^{\nu\dagger}_{\vect p}\ee^{\ii p\cdot x}\big).
\label{eq:numodes}
\end{equation}
By the massless Dirac equation,
$\ii\partial_t\nu_L=-\ii\vect\alpha\cdot\nabla\nu_L$. Note
that in Eq.~\eqref{eq:numodes} both derivatives change sign
on going from the positive- to the negative-frequency term.
Therefore,
\begin{equation*}
 (\vect\alpha\cdot\vect p)u_{\vect p}=|\vect p|u_{\vect p},
 \qquad
 (\vect\alpha\cdot\vect p)v_{\vect p}=|\vect p|v_{\vect p}.
\end{equation*}
For example, let $\zeta_{\vect p}$ be a normalized
two-component spinor satisfying
$(\vect\sigma\cdot\widehat{\vect p})\zeta_{\vect p}
=-\zeta_{\vect p}$. In the Dirac representation of
Eq.~\eqref{eq:gamma5D}, one possible phase convention is
\begin{equation*}
 u_{\vect p}=v_{\vect p}=\frac1{\sqrt2}
 \begin{pmatrix}\zeta_{\vect p}\\-\zeta_{\vect p}\end{pmatrix}.
\end{equation*}
Both spinors are thus of chirality $-1$. The two terms in
Eq.~\eqref{eq:numodes} differ in the signs of their
frequencies and in the operators associated with the
spinors.

From Eq.~\eqref{eq:EWfermions} the free Hamiltonian
before subtraction of the vacuum energy is
\begin{equation*}
 H_\nu^{\rm free}
 =\int\dd^3x\,\nu_L^\dagger(-\ii\vect\alpha\cdot\nabla)\nu_L
 =\int\dd^3x\,\nu_L^\dagger\ii\partial_t\nu_L.
\end{equation*}
In the last equality we have used the free field equation.
On substituting Eq.~\eqref{eq:numodes}, consider first the
terms involving
$b_{\vect p}^{\nu\dagger}d_{\vect q}^{\nu\dagger}$. The
spatial integration requires $\vect q=-\vect p$. In this
case $u_{\vect p}^\dagger v_{-\vect p}=0$, since
$u_{\vect p}$ and $v_{-\vect p}$ belong to the two different
eigenvalues $|\vect p|$ and $-|\vect p|$ of the Hermitian
matrix $\vect\alpha\cdot\vect p$. The pair annihilation
terms vanish for the same reason. By further noting that
$\ii\partial_t$ acting on the two exponentials gives
$|\vect p|$ and $-|\vect p|$, respectively, we obtain
\begin{equation*}
 H_\nu^{\rm free}=\sum_{\vect p}|\vect p|
 (b_{\vect p}^{\nu\dagger}b_{\vect p}^{\nu}
 -d_{\vect p}^{\nu}d_{\vect p}^{\nu\dagger}).
\end{equation*}
Using $d_{\vect p}^\nu d_{\vect p}^{\nu\dagger}
=1-d_{\vect p}^{\nu\dagger}d_{\vect p}^\nu$ and dropping
the vacuum energy, we obtain
\begin{equation}
 H_\nu^{(0)}=\sum_{\vect p}|\vect p|
  (b_{\vect p}^{\nu\dagger}b_{\vect p}^{\nu}
   +d_{\vect p}^{\nu\dagger}d_{\vect p}^{\nu}).
\label{eq:nufree}
\end{equation}
Consider now the neutrino current in
Eq.~\eqref{eq:nuchiral}. With normal ordering taken with
respect to the neutrino vacuum, it reads
\begin{equation}
 j_\nu^\mu(x)={:}\bar\nu_L(x)\gamma^\mu\nu_L(x){:}.
\label{eq:nucurrent}
\end{equation}
Here, the current is local and there is no spatial
integration to impose the condition $\vect q=-\vect p$ on
the pair creation term. By inserting Eq.~\eqref{eq:numodes}
at $t=0$, we obtain four products of mode operators, which
we group as
\begin{equation}
 j_\nu^\mu=j_{\rm sc}^\mu+j_{\rm cr}^\mu+(j_{\rm cr}^\mu)^\dagger.
\label{eq:nuop}
\end{equation}
The creation operators in $\bar\nu_L$ and $\nu_L$
give the pair creation term
\begin{equation}
 j_{\rm cr}^\mu(\vect x)
 =\frac1{\mathcal V}\sum_{\vect p,\vect q}
       \ee^{-\ii(\vect p+\vect q)\cdot\vect x}
 \,(\bar u_{\vect p}\gamma^\mu v_{\vect q})
       b_{\vect p}^{\nu\dagger}d_{\vect q}^{\nu\dagger}.
\label{eq:pair}
\end{equation}
Its Hermitian conjugate describes pair annihilation. The
other two terms are responsible for scattering. By normal
ordering, $d^\nu_{\vect q}d^{\nu\dagger}_{\vect p}$ is
replaced by $-d^{\nu\dagger}_{\vect p}d^\nu_{\vect q}$, and
we have
\begin{equation}
 j_{\rm sc}^\mu(\vect x)
 =\frac1{\mathcal V}\sum_{\vect p,\vect q}
 \ee^{-\ii(\vect p-\vect q)\cdot\vect x}
 \left[
 \begin{aligned}
 &(\bar u_{\vect p}\gamma^\mu u_{\vect q})
   b_{\vect p}^{\nu\dagger}b_{\vect q}^\nu\\
 &-(\bar v_{\vect q}\gamma^\mu v_{\vect p})
   d_{\vect p}^{\nu\dagger}d_{\vect q}^\nu
 \end{aligned}
 \right].
\label{eq:scattering}
\end{equation}
In the first line of Eq.~\eqref{eq:scattering}, $\vect q$
and $\vect p$ denote the incoming and outgoing momenta,
respectively. To use the same convention in the second line,
we have interchanged the two spinor labels. The momentum
transferred to the neutrino field is thus $\vect p-\vect q$
for scattering and $\vect p+\vect q$ for pair creation.

\subsection{System--environment Hamiltonian}
\label{sec:example}

With the massive fields retained in
Eq.~\eqref{eq:EWcanonical}, one may take the fermions as the
system and the boson fields as the environment. In this
case, we have
\begin{equation*}
 \HS=H_{\rm f}^{(0)}+H_C+H_{\rm contact},\quad
 \HE=H_{\rm bos}^{(0)},\quad \HI=H_{\rm lin}.
\end{equation*}
Here, the contact term is included in $\HS$ since it
involves only fermion operators. For each wave vector, there
are three oscillator modes associated with each massive
vector field.

Let us now return to the atom in Sec.~\ref{sec:dipole} and
start from the low-energy Hamiltonian in
Eq.~\eqref{eq:EWlow}. As in Sec.~\ref{sec:photonSE}, the
system consists of the internal degrees of freedom of the
atom. The environment now includes, besides radiation,
neutrinos and antineutrinos of all three flavors. We neglect
nuclear recoil and retain one nuclear spin multiplet with
fixed $N_p$ and $N_n$. We restrict the neutrino modes to
energies below the thresholds for changing the nuclear
species or producing charged lepton pairs. For the photon
modes we retain Eq.~\eqref{eq:cut}.

The QED part of Eq.~\eqref{eq:EWlow} reduces to
$H_{\rm dip}$ of Eq.~\eqref{eq:dipham} under the
approximations of Sec.~\ref{sec:dipole}. It remains to
separate the atomic and neutrino operators in
$\Hcal_{\rm weak}^{\rm eff}$.

To proceed, we first express the weak current in the
electric-dipole representation. The transformation $U$ of
Eq.~\eqref{eq:Ud} commutes with the positions and spins of
the electrons and hence leaves both densities in
Eq.~\eqref{eq:atomicdensities} unchanged. For the terms
linear in the electron velocity, we have to transform also
the kinetic momentum in Eq.~\eqref{eq:velocitycurrents}. In
the dipole approximation, the vector potential is taken at
the nuclear position $\vect R$. By
Eq.~\eqref{eq:Utransforms}, we have
\begin{equation}
 U[\vect p_a+e\vect A_{T,\Lambda}(\vect R)]U^\dagger=\vect p_a.
\label{eq:kintrans}
\end{equation}
Thus, to the order considered here, the electron current
involves only atomic operators.

Since $J_h$ contains no neutrino field, the coupling of the
atom to neutrinos comes from the neutral and charged
currents in Eq.~\eqref{eq:Heffweak}. Let us consider first
the neutral current. For the particles under consideration,
we have from Eq.~\eqref{eq:currents}
\begin{equation*}
 j_Z^\mu=j_{Z,\rm at}^\mu+\sum_\alpha j_{\nu_\alpha}^\mu,
\end{equation*}
where $j_{Z,\rm at}^\mu$ is the sum of the electron and
nuclear neutral currents. Interchanging an atomic current
and a neutrino current involves four interchanges of fermion
fields. The two currents thus commute, and the two cross
terms in $j_Z^\mu j_{Z,\mu}$ are equal. The factor
$\GF/\sqrt2$ in Eq.~\eqref{eq:Heffweak} is then doubled to
$\sqrt2\GF$, giving
\begin{equation}
 \HI^{\rm NC}=\sqrt2\GF\sum_\alpha\int\dd^3x\,
 j_{Z,\rm at}^\mu(\vect x)\otimes j_{\nu_\alpha,\mu}(\vect x).
\label{eq:seNC}
\end{equation}
The term quadratic in $j_{Z,\rm at}^\mu$ contributes to the
internal energy of the atom. For a dilute neutrino
environment, we neglect the term quadratic in the neutrino
currents.

Consider next the product $j_C^\mu j_{C,\mu}^\dagger$ in
Eq.~\eqref{eq:Heffweak}. The product of two quark currents
acts on the nucleus alone, while that of a quark current and
a lepton current changes the nuclear charge. The latter has
vanishing matrix elements within the nuclear multiplet under
consideration. Since the electron is the only charged lepton
present in the atom, the only term in this product that
couples the atom to neutrinos is
\begin{equation*}
 (\bar\nu_e\gamma^\mu P_L\psi_e)
 (\bar\psi_e\gamma_\mu P_L\nu_e).
\end{equation*}
Each factor still contains an electron field and a neutrino
field. To separate the system and environment operators, we
need to bring the two electron fields together and likewise
the two neutrino fields.

Let us use the chiral representation, in which a left-handed
field has only two nonzero components. For two such spinors
$\xi$ and $\zeta$, the current reads
$\xi^\dagger\bar\sigma^\mu\zeta$, with
$\bar\sigma^\mu=(I_2,-\vect\sigma)$. The completeness
relation of the Pauli matrices gives
\begin{equation*}
\thinmuskip=2.5mu\medmuskip=3mu\thickmuskip=4mu
 (\bar\sigma^\mu)_{ab}(\bar\sigma_\mu)_{cd}
 =\delta_{ab}\delta_{cd}-\sum_i\sigma^i_{ab}\sigma^i_{cd}
 =2(\delta_{ab}\delta_{cd}-\delta_{ad}\delta_{cb}).
\end{equation*}
The last expression changes sign upon interchanging $b$ and
$d$. Interchanging the corresponding fermion fields gives
another minus sign. Here, as in Eq.~\eqref{eq:EWcontact}, we
omit contractions at coincident points. The two minus signs
thus cancel and we obtain the Fierz identity
\begin{equation*}
 (\bar\nu_e\gamma^\mu P_L\psi_e)(\bar\psi_e\gamma_\mu P_L\nu_e)
 =(\bar\psi_e\gamma^\mu P_L\psi_e)
          (\bar\nu_e\gamma_\mu P_L\nu_e).
\end{equation*}
By our convention, the second factor is just $j_{\nu_e,\mu}$
of Eq.~\eqref{eq:nucurrent}. On writing
$P_L=(I_4-\gamma^5)/2$ in the first factor, we see that the
factor $1/2$ combines with $4\GF/\sqrt2$ in
Eq.~\eqref{eq:Heffweak} to give the charged-current
contribution
\begin{equation}
 \HI^{\rm CC}=\sqrt2\GF\int\dd^3x\,
 \bar\psi_e\gamma^\mu(1-\gamma^5)\psi_e\otimes j_{\nu_e,\mu}.
\label{eq:seCC}
\end{equation}
Here and below, operators under a spatial integral are
evaluated at the same point unless otherwise indicated.

Comparing Eqs.~\eqref{eq:seNC} and \eqref{eq:seCC}, we find
it convenient to introduce, for each neutrino flavor, the
atomic current
\begin{equation}
 J_\alpha^\mu=j_{Z,\rm at}^\mu
 +\delta_{\alpha e}\bar\psi_e\gamma^\mu(1-\gamma^5)\psi_e.
\label{eq:Jflavor}
\end{equation}
In terms of the vector and axial-vector currents introduced
in Sec.~\ref{sec:matching}, the electron part of
$J_\alpha^\mu$ reads
$g_V^{e\alpha}j_{V,e}^\mu-g_A^{e\alpha}j_{A,e}^\mu$. For
electron neutrinos, the charged current adds unity to both
the vector and axial-vector coupling constants. For the
other two flavors, only the neutral current contributes. We
thus have~\cite{PDG2024}
\begin{equation}
 g_V^{e\alpha}=-\tfrac12+2\sW^2+\delta_{\alpha e},\qquad
 g_A^{e\alpha}=-\tfrac12+\delta_{\alpha e}.
\label{eq:flavor}
\end{equation}
To lowest order in the electron velocity, the interaction of
the electrons with neutrinos of flavor $\alpha$ reads
\begin{equation*}
\begin{aligned}
 \HI^{e\nu_\alpha}\simeq{}&\sqrt2\GF\int\dd^3x\,
    g_V^{e\alpha} n_e\otimes j_{\nu_\alpha}^0\\
 &+2\sqrt2\GF\int\dd^3x\,
    g_A^{e\alpha} S_e^i\otimes j_{\nu_\alpha}^i .
\end{aligned}
\end{equation*}
Here, the plus sign in the second line arises from the two
minus signs, one in
$\vect J_{\alpha,e}\simeq-2g_A^{e\alpha}\vect S_e$ and the
other in the spatial part of the four-vector scalar product.

Adding the two contributions to the Hamiltonian of
Eq.~\eqref{eq:dipham}, we obtain
\begin{equation}
 H=\HS+\HE+\HI^\gamma+\HI^\nu,
\label{eq:finalSE}
\end{equation}
with
\begin{equation}
\begin{aligned}
 \HS&=H_{\rm at}+H_{\rm pol}+\delta H_{\rm at}^{\rm weak},\\
 \HE&=H_{{\rm rad},\Lambda}+\sum_\alpha H_{\nu_\alpha}^{(0)}.
\end{aligned}
\label{eq:freeSE}
\end{equation}
Here, $\delta H_{\rm at}^{\rm weak}$ denotes the part of
$\int\dd^3x\,\Hcal_{\rm weak}^{\rm eff}$ acting on the atom
alone. We omit the constant nuclear energy common to the
multiplet. The free photon and neutrino Hamiltonians are
given by Eqs.~\eqref{eq:Hradmodes} and \eqref{eq:nufree},
respectively. The interactions read
\begin{subequations}\label{eq:bothI}
\begin{align}
 \HI^\gamma&=\sum_\ell S_\ell\otimes B_\ell,
 \label{eq:photonEW}\\
 \HI^\nu&=\sqrt2\GF\sum_\alpha\int\dd^3x\,
 J_\alpha^\mu(\vect x)\otimes j_{\nu_\alpha,\mu}(\vect x).
 \label{eq:nuH}
\end{align}
\end{subequations}
The operators $S_\ell$ and $B_\ell$ are given by
Eq.~\eqref{eq:photonSBop}. Note that in the dipole
approximation the radiation field is taken at the nuclear
position $\vect R$, whereas in Eq.~\eqref{eq:nuH} the
neutrino current is taken at each point $\vect x$ of the
atom.

Let $\ket g$ and $\ket e$ be two eigenstates of $\HS$ in
Eq.~\eqref{eq:freeSE}, with $\omega_0=E_e-E_g>0$. For the
coupling to radiation, we need the matrix elements of the
electric dipole moment. For the coupling to neutrinos, the
corresponding quantities are the matrix elements of the
atomic current,
\begin{equation*}
 J_{\alpha,mn}^\mu(\vect x)=\bra m J_\alpha^\mu(\vect x)\ket n,
 \qquad m,n=g,e.
\end{equation*}
Taking the atomic matrix element of Eq.~\eqref{eq:nuH}, we
obtain an operator acting on the neutrino Fock space,
\begin{equation}
\begin{aligned}
 B_{mn}&\equiv\bra m\HI^\nu\ket n\\
 &=\sqrt2\GF\sum_\alpha\int\dd^3x\,
 J_{\alpha,mn}^\mu(\vect x)j_{\nu_\alpha,\mu}(\vect x).
\end{aligned}
\label{eq:Bmn}
\end{equation}
In the expansion of $j_{\nu_\alpha,\mu}$, each product of
two mode operators is associated with a phase factor
$\ee^{-\ii\vect k\cdot\vect x}$. As seen from
Eqs.~\eqref{eq:pair} and \eqref{eq:scattering}, $\vect k$ is
the momentum transferred to the neutrino field. The spatial
integration in Eq.~\eqref{eq:Bmn} thus gives the Fourier
transform of the atomic current matrix element. Taking the
nucleus as the origin for this transform, we introduce the
atomic form factors
\begin{equation}
 F_{\alpha,mn}^\mu(\vect k)=\int\dd^3x\,
 \ee^{-\ii\vect k\cdot(\vect x-\vect R)}
 J_{\alpha,mn}^\mu(\vect x).
\label{eq:form}
\end{equation}
The coefficient of the corresponding product of the spinor
bilinear and the mode operators is then
\begin{equation}
 K_{\alpha,mn}^\mu(\vect k)
 =\frac{\sqrt2\GF}{\mathcal V}\,
 \ee^{-\ii\vect k\cdot\vect R}F_{\alpha,mn}^\mu(\vect k).
\label{eq:modeK}
\end{equation}
Here, $1/\mathcal V$ results from the two normalization
factors $1/\sqrt{\mathcal V}$ in Eq.~\eqref{eq:numodes}. By
the Hermiticity of $J_\alpha^\mu$, we have
$K_{\alpha,nm}^\mu(\vect k)=
[K_{\alpha,mn}^\mu(-\vect k)]^*$.

As an illustration, let us consider the emission of a
neutrino and an antineutrino of momenta $\vect p$ and
$\vect q$, respectively, in the transition from $\ket e$ to
$\ket g$. Let $\ket{0_\nu}$ be the vacuum of the free modes
in Eq.~\eqref{eq:numodes}. The two-particle state reads
\begin{equation*}
 \ket{\nu_{\alpha,\vect p}\bar\nu_{\alpha,\vect q}}
 =b_{\vect p}^{\nu_\alpha\dagger}d_{\vect q}^{\nu_\alpha\dagger}
 \ket{0_\nu}.
\end{equation*}
Only $j_{\rm cr}^\mu$ has a nonvanishing matrix element
between this state and the vacuum. Substituting
Eq.~\eqref{eq:pair} into Eq.~\eqref{eq:Bmn}, we have
\begin{equation}
 \bra{\nu_{\alpha,\vect p}\bar\nu_{\alpha,\vect q}}
 B_{ge}\ket{0_\nu}
 =K_{\alpha,ge}^\mu(\vect p+\vect q)\,
 \bar u_{\vect p}\gamma_\mu v_{\vect q}.
\label{eq:pairmatrix}
\end{equation}
Neglecting the recoil energy, we have
$|\vect p|+|\vect q|=\omega_0$ by energy conservation in the
massless limit. Since the atom can take up momentum,
$\vect p$ and $\vect q$ need not be opposite. Their sum
satisfies
\begin{equation*}
 |\vect k|=|\vect p+\vect q|\leq|\vect p|+|\vect q|=\omega_0.
\end{equation*}
For pair emission, the condition $\omega_0 a_{\rm at}\ll1$
of Sec.~\ref{sec:dipole} thus implies
$|\vect k|a_{\rm at}\ll1$ as well. For scattering, on the
other hand, we have $\vect k=\vect p-\vect q$. The atomic
level spacing determines the energy difference of the two
modes and imposes no such upper bound on $|\vect k|$. In
either case, the local interaction in Eq.~\eqref{eq:nuH}
applies as long as the momentum transfer is small compared
with the weak scale.

Let us first consider the case of $|\vect k|a_{\rm at}\ll1$
and expand the exponential in Eq.~\eqref{eq:form}. For the
time component of the vector current, the zeroth-order term
gives the total vector charge. By
Eqs.~\eqref{eq:neutralcharge} and \eqref{eq:Jflavor}, we
have
\begin{equation*}
 Q_{\alpha,V}=\big(-\tfrac12 N_n+\delta_{\alpha e}N_e\big)I_{\rm S}.
\end{equation*}
The matrix element of this charge between $\ket g$ and
$\ket e$ vanishes by orthogonality. For two states of
opposite parity, the matrix element of the integrated spin
density also vanishes, since spin is unchanged under spatial
inversion. Here we have neglected the small admixture of
states of opposite parity due to the weak interaction.

Consider, in particular, an allowed electric dipole
transition. Let $\vect d_{ge}=\bra g\vect d\ket e$ and
denote the electron vector part of $F_{\alpha,ge}^\mu$ by
$F_{\alpha,V}^\mu$. Substituting the expression for
$n_e(\vect x)$ in Eq.~\eqref{eq:atomicdensities}, we obtain
\begin{equation*}
 F_{\alpha,V}^0(\vect k)
 =g_V^{e\alpha}\bra g\sum_a\ee^{-\ii\vect k\cdot\vect x_a}\ket e
\end{equation*}
to lowest order in the electron velocity. The constant term
in the expansion vanishes, while the term linear in
$\vect k$ is proportional to $\bra g\sum_a\vect x_a\ket e$.
This, together with Eq.~\eqref{eq:dipole}, gives
\begin{equation}
 F_{\alpha,V}^0(\vect k)
 \simeq-\ii g_V^{e\alpha}\vect k\cdot\bra g\sum_a\vect x_a\ket e
 =\frac{\ii g_V^{e\alpha}}{e}\vect k\cdot\vect d_{ge}.
\label{eq:weakdipcharge}
\end{equation}
For the spatial components of the vector current, we have a
contribution already at $\vect k=0$. The derivative term in
Eq.~\eqref{eq:velocitycurrents} vanishes upon spatial
integration, while the two terms in the convection current
give equal contributions by partial integration. It follows
from Eq.~\eqref{eq:kintrans} that
\begin{equation}
 \vect F_{\alpha,V}(\vect 0)
 \simeq g_V^{e\alpha}\bra g\sum_a\frac{\vect p_a}{m_e}\ket e.
\label{eq:convection}
\end{equation}
By noting that both the Coulomb potential and $H_{\rm pol}$
commute with $\vect d$, we have
\begin{equation*}
 \ii[H_{\rm at}+H_{\rm pol},\vect d]
 =-e\sum_a\frac{\vect p_a}{m_e}.
\end{equation*}
In the above commutator we may replace
$H_{\rm at}+H_{\rm pol}$ by $\HS$, since the resulting
correction to $\HI^\nu$ is of second order in $\GF$. Taking
the matrix element, we have
\begin{equation*}
 \ii\bra g[\HS,\vect d]\ket e
 =\ii(E_g-E_e)\vect d_{ge}=-\ii\omega_0\vect d_{ge}.
\end{equation*}
Substitution into Eq.~\eqref{eq:convection} gives
\begin{equation}
 \vect F_{\alpha,V}(\vect 0)
 \simeq\frac{\ii g_V^{e\alpha}}{e}\omega_0\vect d_{ge}.
\label{eq:weakdipcurrent}
\end{equation}
We see that in the long-wavelength limit the transition
dipole moment also determines the leading contribution of
the electron vector current to $B_{ge}$. In particular,
Eqs.~\eqref{eq:weakdipcharge} and \eqref{eq:weakdipcurrent}
give
\begin{equation*}
 \omega_0 F_{\alpha,V}^0(\vect k)
 \simeq\vect k\cdot\vect F_{\alpha,V}(\vect 0),
\end{equation*}
in agreement with the conservation of the vector current to
this order. The axial current involves the spin densities
and, to first order in the electron velocity, also the
axial charge in Eq.~\eqref{eq:velocitycurrents}.

We now consider the two-level atom. When transitions to the
other levels are negligible, we use the projection
$P_2=\ket g\bra g+\ket e\bra e$ as in
Sec.~\ref{sec:photonSE}. We first retain the full form
factors in Eq.~\eqref{eq:form} and shall return to the
long-wavelength limit in Sec.~\ref{sec:hybrid}.

For the coupling to radiation, we have
Eq.~\eqref{eq:photonItwo} with
\begin{equation*}
\begin{aligned}
 S_\ell^{(2)}&=P_2 S_\ell P_2
 =\sum_{m,n=g,e}(\vect d_{mn}\cdot\vect\epsilon_\ell)
 \ket m\bra n,\\
 B_\ell&=-\sqrt{\frac{\omega_\ell}{2\mathcal V}}\,
 (c_\ell+c_\ell^\dagger).
\end{aligned}
\end{equation*}
Here, $\vect d_{mn}=\bra m\vect d\ket n$ and we have
absorbed the phase at the nuclear position into $c_\ell$ as
in Eq.~\eqref{eq:photonphase}.

For the coupling to neutrinos, we apply $P_2$ on both sides
of the interaction Hamiltonian in Eq.~\eqref{eq:nuH} and
obtain
\begin{equation}
\begin{aligned}
 P_2\HI^\nu P_2={}&\ket g\bra g\otimes B_{gg}
                 +\ket e\bra e\otimes B_{ee}\\
 &+s_-\otimes B_{ge}+s_+\otimes B_{ge}^\dagger,
\end{aligned}
\label{eq:projnu}
\end{equation}
where $s_-=\ket g\bra e$, $s_+=s_-^\dagger$, and we have
used $B_{eg}=B_{ge}^\dagger$. The first two terms describe
the interaction with the neutrino field for the atom in
$\ket g$ and $\ket e$, respectively. Introducing
\begin{equation*}
 B_0=\frac{B_{ee}+B_{gg}}{2},\qquad
 B_z=\frac{B_{ee}-B_{gg}}{2},
\end{equation*}
we can write their sum as
$I_{\rm S}\otimes B_0+s_z\otimes B_z$, with
$s_z=\ket e\bra e-\ket g\bra g$. Since $B_0$ is common to
both levels, we include it in the environment Hamiltonian.

To obtain the mode expansions of $B_0$ and $B_z$, we take
the same linear combinations of the coefficients in
Eq.~\eqref{eq:modeK}, i.e.,
\begin{equation*}
\begin{aligned}
 K_{\alpha,0}^\mu(\vect k)
 &=\tfrac12\big[K_{\alpha,ee}^\mu(\vect k)
              +K_{\alpha,gg}^\mu(\vect k)\big],\\
 K_{\alpha,z}^\mu(\vect k)
 &=\tfrac12\big[K_{\alpha,ee}^\mu(\vect k)
              -K_{\alpha,gg}^\mu(\vect k)\big].
\end{aligned}
\end{equation*}
For the two levels, the integrated vector charge is the
same. At $\vect k=0$ it thus contributes only to $B_0$. At
finite $\vect k$, however, the two charge distributions may
have different form factors and hence give a contribution to
$B_z$.

Let $r=0,z,ge,eg$ refer to $B_0$, $B_z$, $B_{ge}$, and
$B_{ge}^\dagger$, respectively. For each flavor we
abbreviate $b_{\vect p}=b_{\vect p}^{\nu_\alpha}$ and
$d_{\vect p}=d_{\vect p}^{\nu_\alpha}$ in the following
expression. With $\vect k_\pm=\vect p\pm\vect q$,
substitution of Eqs.~\eqref{eq:pair} and
\eqref{eq:scattering} into Eq.~\eqref{eq:Bmn} gives
\begin{equation}
\begin{aligned}
 B_r=\sum_{\alpha,\vect p,\vect q}\Big[&
 K_{\alpha,r}^\mu(\vect k_-)
 (\bar u_{\vect p}\gamma_\mu u_{\vect q})
 b_{\vect p}^\dagger b_{\vect q}\\
 &-K_{\alpha,r}^\mu(\vect k_-)
 (\bar v_{\vect q}\gamma_\mu v_{\vect p})
 d_{\vect p}^\dagger d_{\vect q}\\
 &+K_{\alpha,r}^\mu(\vect k_+)
 (\bar u_{\vect p}\gamma_\mu v_{\vect q})
 b_{\vect p}^\dagger d_{\vect q}^\dagger\\
 &+K_{\alpha,r}^\mu(-\vect k_+)
 (\bar v_{\vect q}\gamma_\mu u_{\vect p})
 d_{\vect q} b_{\vect p}\Big].
\end{aligned}
\label{eq:Bmodesnu}
\end{equation}
The first and second lines describe neutrino and
antineutrino scattering, respectively. The minus sign in the
second line results from normal ordering. The third and
fourth lines describe pair creation and annihilation,
respectively. In taking the Hermitian conjugate of the pair
creation term in the current, we reverse the order of the
two operators and take the complex conjugate of the phase
factor. This gives $d_{\vect q}b_{\vect p}$ and $-\vect k_+$
in the last line. Note that
$K_{\alpha,ge}^\mu(-\vect k_+)
=[K_{\alpha,eg}^\mu(\vect k_+)]^*$.
Thus the pair annihilation term in $B_{ge}$ is the Hermitian
conjugate of the pair creation term in $B_{eg}$. Of the four
operators, only $B_0$ and $B_z$ are necessarily Hermitian.

Taking $(E_e+E_g)/2$ as the energy origin and omitting the
photon zero-point energy, we obtain for the two-level atom
and its environment
\begin{equation*}
 H^{(2)}=\HS^{(2)}+\HE^{(2)}+\HI^{(2)},
\end{equation*}
where
\begin{subequations}\label{eq:twoEW}
\begin{align}
 \HS^{(2)}&=\frac{\omega_0}{2}s_z,
 \label{eq:twoEWS}\\
 \HE^{(2)}&=\begin{aligned}[t]
 &\sum_\ell\omega_\ell c_\ell^\dagger c_\ell\\
 &+\sum_{\alpha,\vect p}|\vect p|\big(
 b_{\vect p}^{\nu_\alpha\dagger} b_{\vect p}^{\nu_\alpha}
 +d_{\vect p}^{\nu_\alpha\dagger} d_{\vect p}^{\nu_\alpha}\big)+B_0,
 \end{aligned}\label{eq:twoEWE}\\
 \HI^{(2)}&=\begin{aligned}[t]
 &\sum_\ell S_\ell^{(2)}\otimes B_\ell\\
 &+s_z\otimes B_z+s_-\otimes B_{ge}
 +s_+\otimes B_{ge}^\dagger.
 \end{aligned}\label{eq:twoEWI}
\end{align}
\end{subequations}
Here, the level spacing $\omega_0$ includes the
contributions from $H_{\rm pol}$ and
$\delta H_{\rm at}^{\rm weak}$. The mode operators in
Eq.~\eqref{eq:twoEWE} are those of the free fields, although
$\HE^{(2)}$ also contains $B_0$. In the coupling to
neutrinos, the term $s_z\otimes B_z$ leaves the atomic level
unchanged, while the terms involving $s_-$ and $s_+$ give
rise to the downward and upward transitions, respectively.

As discussed in Sec.~\ref{sec:photonSE}, the
atom--radiation Hamiltonian has the Caldeira--Leggett
form before projection. For two states of opposite parity
and a real $\vect d_{eg}$, the photon coupling in
Eq.~\eqref{eq:twoEWI} is just that of the spin--boson
model in Eq.~\eqref{eq:spinboson}. Here we have neglected
the small parity admixtures due to the weak interaction.
No rotating-wave approximation has been made.

Let us compare the coupling to neutrinos with the
hybridization term of the Anderson impurity
model~\cite{Anderson1961},
\begin{equation}
 H_{\rm hyb}=\sum_{k,\sigma}
 \big(V_k f_\sigma^\dagger c_{k\sigma}
 +V_k^*c_{k\sigma}^\dagger f_\sigma\big).
\label{eq:AndersonHyb}
\end{equation}
Here, $f_\sigma$ and $c_{k\sigma}$ annihilate an electron
of spin $\sigma$ in the impurity orbital and the conduction
state $k$, respectively. Each term changes the impurity
occupation by one. In our case, $\ket g$ and $\ket e$
have the same number of electrons. Moreover, each
term of Eq.~\eqref{eq:Bmodesnu} conserves the difference
between the numbers of neutrinos and antineutrinos. Acting
on the vacuum, $B_{ge}$ can create a pair but cannot create
a single neutrino. Thus the Anderson hybridization term is
absent.

\subsection{Hybrid modes of the neutrino field}
\label{sec:hybrid}

In the Kondo model, the impurity spin is coupled to
products of two hybrid modes, each being a linear
combination of conduction electron operators~\cite{Su2023}.
Let us write Eq.~\eqref{eq:Bmodesnu} in a similar form.
Consider, for instance, the term with
$b_{\vect p}^\dagger b_{\vect q}$. In general,
$F_{\alpha,r}^\mu(\vect p-\vect q)$ cannot be written as
a product of a function of $\vect p$ and one of $\vect q$.
The exponential in Eq.~\eqref{eq:form}, however, has just
this property. We thus carry out the two momentum sums
separately before the spatial integration.

For convenience, we make a particle--hole transformation
for the antineutrinos,
\begin{equation}
 \eta_{\alpha+,\vect p}=b_{\vect p}^{\nu_\alpha},\qquad
 \eta_{\alpha-,\vect p}=d_{\vect p}^{\nu_\alpha\dagger}.
\label{eq:nuholes}
\end{equation}
In $\ket{0_\nu}$ the $+$ modes are empty and the $-$
modes are occupied. Creating an antineutrino amounts to
emptying a $-$ mode. With $\lambda=\pm1$, we have from
Eq.~\eqref{eq:nufree}
\begin{equation*}
 H_{\nu_\alpha}^{(0)}=\sum_{\lambda,\vect p}
 \lambda|\vect p|\,{:}\eta_{\alpha\lambda,\vect p}^\dagger
 \eta_{\alpha\lambda,\vect p}{:}.
\end{equation*}
Normal ordering is still taken with respect to
$\ket{0_\nu}$. Since ${:}d_{\vect p}d_{\vect p}^\dagger{:}
=-d_{\vect p}^\dagger d_{\vect p}$, the antineutrino
energy is positive.

Using the spinors given below Eq.~\eqref{eq:numodes}, we
introduce, at $t=0$, the two hybrid modes
\begin{subequations}\label{eq:nuhybrid}
\begin{align}
 \hat\Phi_{\alpha s}^-(\vect x)
 &=\sum_{\lambda,\vect p}w_{s,\lambda\vect p}(\vect x)
   \eta_{\alpha\lambda,\vect p},
 \label{eq:nuphim}\\
 w_{s,\lambda\vect p}(\vect x)
 &=\frac{\zeta_{\vect p,s}}{\sqrt{\mathcal V}}\,
   \ee^{\ii\lambda\vect p\cdot\vect x},
 \label{eq:nuw}
\end{align}
\end{subequations}
and write $\hat\Phi_{\alpha s}^+=(\hat\Phi_{\alpha s}^-)^\dagger$.
Here, $s=1,2$ labels the two components of the same
negative-helicity spinor $\zeta_{\vect p}$. Denoting the
polar and azimuthal angles of $\vect p$ by $\theta_{\vect p}$
and $\varphi_{\vect p}$, respectively, we may choose
\begin{equation*}
 \zeta_{\vect p}=
 \begin{pmatrix}
 -\ee^{-\ii\varphi_{\vect p}}\sin(\theta_{\vect p}/2)\\
 \cos(\theta_{\vect p}/2)
 \end{pmatrix}.
\end{equation*}
The two signs of $\lambda$ in Eq.~\eqref{eq:nuw} give
opposite phases for $b_{\vect p}^{\nu_\alpha}$ and
$d_{\vect p}^{\nu_\alpha\dagger}$. Arranging the two
$\hat\Phi_{\alpha s}^-$ in a column $\hat\Phi_\alpha^-$,
we have in the Dirac representation
\begin{equation*}
 \nu_{\alpha L}(\vect x)=\frac1{\sqrt2}
 \begin{pmatrix}\hat\Phi_\alpha^-(\vect x)\\
                -\hat\Phi_\alpha^-(\vect x)\end{pmatrix}.
\end{equation*}
In $j_{\nu_\alpha}^0={:}\nu_{\alpha L}^\dagger\nu_{\alpha L}{:}$,
the upper and lower components give equal contributions.
For $j_{\nu_\alpha}^i$, the matrix $\alpha^i$ interchanges
the upper and lower components and multiplies each by
$\sigma^i$. This gives an additional minus sign. Lowering
the current index, we thus have
\begin{equation}
 j_{\nu_\alpha,\mu}(\vect x)=\sum_{ss'}
 (\bar\sigma_\mu)_{ss'}\,
 {:}\hat\Phi_{\alpha s}^+(\vect x)
    \hat\Phi_{\alpha s'}^-(\vect x){:},
\label{eq:nuPhij}
\end{equation}
where $\bar\sigma_\mu=(I_2,\vect\sigma)$. Substitution
into Eq.~\eqref{eq:Bmn} gives
\begin{equation}
\begin{aligned}
 B_r={}&\sqrt2\GF\sum_{\alpha,ss'}\int\dd^3x\,
 J_{\alpha,r}^\mu(\vect x)(\bar\sigma_\mu)_{ss'}\\
 &\times{:}\hat\Phi_{\alpha s}^+(\vect x)
           \hat\Phi_{\alpha s'}^-(\vect x){:}.
\end{aligned}
\label{eq:nuPhiB}
\end{equation}
Here, $J_{\alpha,0}^\mu=(J_{\alpha,ee}^\mu+J_{\alpha,gg}^\mu)/2$
and $J_{\alpha,z}^\mu=(J_{\alpha,ee}^\mu-J_{\alpha,gg}^\mu)/2$.
The same convention applies to the form factors.

To verify the equivalence of Eqs.~\eqref{eq:nuPhiB} and
\eqref{eq:Bmodesnu}, we note that
\begin{equation*}
 w_{s,\lambda\vect p}^*(\vect x)
 w_{s',\lambda'\vect q}(\vect x)
 =\frac{\zeta_{\vect p,s}^*\zeta_{\vect q,s'}}{\mathcal V}
 \ee^{-\ii(\lambda\vect p-\lambda'\vect q)\cdot\vect x}.
\end{equation*}
For $(\lambda,\lambda')=(+,-)$, for example, we have
$b_{\vect p}^\dagger d_{\vect q}^\dagger$ and
$\vect k=\vect p+\vect q$. Summing over $s$ and $s'$ gives
$\zeta_{\vect p}^\dagger\bar\sigma_\mu\zeta_{\vect q}
=\bar u_{\vect p}\gamma_\mu v_{\vect q}$.
The spatial integral then gives the third line of
Eq.~\eqref{eq:Bmodesnu}. For $(-,+)$ the momentum
transfer is $-\vect p-\vect q$ and we have pair
annihilation. The $(+,+)$ term gives neutrino scattering.
For $(-,-)$, normal ordering gives
${:}d_{\vect p}d_{\vect q}^\dagger{:}
=-d_{\vect q}^\dagger d_{\vect p}$. Interchanging
$\vect p$ and $\vect q$ then gives the second line of
Eq.~\eqref{eq:Bmodesnu}.

Equation~\eqref{eq:nuPhiB} still involves the hybrid modes
at each point of the atom. Consider now the long-wavelength
limit. The phase of the product depends on
$\vect k=\lambda\vect p-\lambda'\vect q$. It thus suffices
to have $|\vect k|a_{\rm at}\ll1$ for the matrix element
under consideration. This can be the case even for large
$|\vect p|$ in nearly forward scattering. For the whole
Hamiltonian a sufficient condition is to restrict both
neutrino and antineutrino momenta to
$|\vect p|<\Lambda_\nu$, with $2\Lambda_\nu a_{\rm at}\ll1$.
For larger momentum transfers we retain the full form
factors in Eq.~\eqref{eq:Bmodesnu}.

Expanding $j_{\nu_\alpha,\mu}(\vect x)$ about the nuclear
position $\vect R$ to first order, we obtain
\begin{equation}
\begin{aligned}
 B_r\simeq{}&\sqrt2\GF\sum_\alpha\big[
 F_{\alpha,r}^\mu(\vect 0)j_{\nu_\alpha,\mu}(\vect R)\\
 &+M_{\alpha,r,i}^\mu\partial_i j_{\nu_\alpha,\mu}(\vect R)\big].
\end{aligned}
\label{eq:Bmoments}
\end{equation}
The first moment of the atomic current is given by
\begin{equation}
\begin{aligned}
 M_{\alpha,r,i}^\mu
 &=\int\dd^3x\,(x_i-R_i)J_{\alpha,r}^\mu(\vect x)\\
 &=\ii\left.\frac{\partial F_{\alpha,r}^\mu(\vect k)}
                  {\partial k_i}\right|_{\vect k=\vect 0}.
\end{aligned}
\label{eq:nuM}
\end{equation}
In momentum space the same approximation amounts to
replacing $F_{\alpha,r}^\mu(\vect k)$ by
$F_{\alpha,r}^\mu(\vect 0)-\ii k_i M_{\alpha,r,i}^\mu$.

By Eq.~\eqref{eq:nuPhij} the derivative acts on either
factor in the product. We thus need
\begin{equation*}
 \hat\Phi_{\alpha,0s}^\pm=\hat\Phi_{\alpha s}^\pm(\vect R),
 \qquad
 \hat\Phi_{\alpha,is}^\pm=\partial_i\hat\Phi_{\alpha s}^\pm(\vect R).
\end{equation*}
Let $u=0,1,2,3$ label the field value and its three spatial
derivatives, respectively. The linear combinations of the
original modes are given explicitly by
\begin{equation}
 \hat\Phi_{\alpha,us}^-=\sum_{\lambda,\vect p}
 w_{us,\lambda\vect p}\eta_{\alpha\lambda,\vect p},
\label{eq:nuHybridLocal}
\end{equation}
where
\begin{subequations}\label{eq:nuWeights}
\begin{align}
 w_{0s,\lambda\vect p}
 &=\frac{\zeta_{\vect p,s}}{\sqrt{\mathcal V}}\,
     \ee^{\ii\lambda\vect p\cdot\vect R},\\
 w_{is,\lambda\vect p}
 &=\ii\lambda p_i w_{0s,\lambda\vect p}.
\end{align}
\end{subequations}
For $\hat\Phi_{\alpha,us}^+$ the coefficients are the
complex conjugates of those in Eq.~\eqref{eq:nuWeights}.
The derivatives on the first and second factors thus
supply $-\ii\lambda p_i$ and $\ii\lambda' q_i$,
respectively. Their sum is just $-\ii k_i$.

We can now write all four operators in
Eq.~\eqref{eq:Bmodesnu} in the form
\begin{equation}
 B_r\simeq\sum_{\alpha,uv,ss'}
 (q_{\alpha,r}^{uv})_{ss'}\,
 {:}\hat\Phi_{\alpha,us}^+\hat\Phi_{\alpha,vs'}^-{:}.
\label{eq:nuBrQ}
\end{equation}
For each $u$ and $v$, $q_{\alpha,r}^{uv}$ is a $2\times2$
matrix in the spinor indices $s$ and $s'$. Comparing with
Eq.~\eqref{eq:Bmoments}, we obtain
\begin{subequations}\label{eq:nuCoeffs}
\begin{align}
 q_{\alpha,r}^{00}
 &=\sqrt2\GF F_{\alpha,r}^\mu(\vect 0)\bar\sigma_\mu,
 \label{eq:nuq00}\\
 q_{\alpha,r}^{i0}=q_{\alpha,r}^{0i}
 &=\sqrt2\GF M_{\alpha,r,i}^\mu\bar\sigma_\mu.
 \label{eq:nuqi0}
\end{align}
\end{subequations}
The two coefficients in Eq.~\eqref{eq:nuqi0} are equal by
the product rule, and $q_{\alpha,r}^{ij}=0$ to this order.
For either four-vector in Eq.~\eqref{eq:nuCoeffs}, the
matrix elements follow from
\begin{equation*}
 a^\mu\bar\sigma_\mu=
 \begin{pmatrix}
 a^0+a^3&a^1-\ii a^2\\
 a^1+\ii a^2&a^0-a^3
 \end{pmatrix}.
\end{equation*}
Thus, for each flavor, two linear combinations suffice at
zeroth order and at most six more are needed at first
order, together with their adjoints. These combinations
need not be orthogonal.

As in Eq.~\eqref{eq:twoEWE}, $B_0$ is included in
$\HE^{(2)}$, which remains quadratic in the mode operators.
Denoting the second line of Eq.~\eqref{eq:twoEWI} by
$\HI^{\nu,(2)}$, we have
\begin{equation}
 \HI^{\nu,(2)}\simeq\sum_{\alpha,uv,ss'}
 \hat Q_{\alpha,us,vs'}\otimes
 {:}\hat\Phi_{\alpha,us}^+\hat\Phi_{\alpha,vs'}^-{:},
\label{eq:nuHybridH}
\end{equation}
where the system operator multiplying each product is
\begin{equation}
\begin{aligned}
 \hat Q_{\alpha,us,vs'}={}&
 (q_{\alpha,z}^{uv})_{ss'}s_z
 +(q_{\alpha,ge}^{uv})_{ss'}s_-\\
 &+(q_{\alpha,eg}^{uv})_{ss'}s_+ .
\end{aligned}
\label{eq:nuSystemQ}
\end{equation}
Here $q_{\alpha,z}^{uv}=(q_{\alpha,ee}^{uv}-q_{\alpha,gg}^{uv})/2$.
The Hermiticity of the atomic current implies
$q_{\alpha,eg}^{uv}=(q_{\alpha,ge}^{vu})^\dagger$ and
$q_{\alpha,z}^{uv}=(q_{\alpha,z}^{vu})^\dagger$. It follows
that $\hat Q_{\alpha,us,vs'}^\dagger=\hat Q_{\alpha,vs',us}$.
In Eq.~\eqref{eq:nuHybridH} we put $\hat\Phi^+$ to the
left of $\hat\Phi^-$ throughout.\footnote{In
Ref.~\cite{Su2023}, both orders are included with a factor
$1/2$. Here ${:}\hat\Phi^-_{b}\hat\Phi^+_{a}{:}
=-{:}\hat\Phi^+_{a}\hat\Phi^-_{b}{:}$ for any two hybrid
modes $a$ and $b$.}

As an illustration, let us return to the electric dipole
transition of Sec.~\ref{sec:example}. For states of definite
parity the diagonal matrix elements of the first moment
of the vector charge density vanish. Since the total charge
is the same for both states, this density contributes to
$B_z$ only at second and higher orders in $\vect k$.
For $B_{ge}$, on the other hand, the first moment of the
electron vector charge density is already nonzero. By
Eq.~\eqref{eq:weakdipcharge}, it is
$-g_V^{e\alpha}\vect d_{ge}/e$. For the spatial current
we have Eq.~\eqref{eq:weakdipcurrent}. Its first moment
vanishes since $(x_i-R_i)j_{V,e}^j$ is even under spatial
inversion and the two states have opposite parities.
Writing $\mathcal G_\alpha=\sqrt2\GF g_V^{e\alpha}/e$,
we obtain for the electron vector part of
Eq.~\eqref{eq:nuCoeffs}
\begin{subequations}\label{eq:nuqDip}
\begin{align}
 q_{\alpha,ge,V}^{00}
 &=\ii\omega_0\mathcal G_\alpha\vect d_{ge}\cdot\vect\sigma,\\
 q_{\alpha,ge,V}^{i0}=q_{\alpha,ge,V}^{0i}
 &=-\mathcal G_\alpha d_{ge,i}I_2 .
\end{align}
\end{subequations}
Equivalently, in terms of the original neutrino current,
\begin{equation}
 B_{ge,V}\simeq-\sum_\alpha \mathcal G_\alpha\vect d_{ge}\cdot
 \big[\nabla j_{\nu_\alpha}^0+\ii\omega_0\vect j_{\nu_\alpha}\big]_{\vect R}.
\label{eq:nuBdip}
\end{equation}
For pair emission, $|\vect k|$ can be of the order of
$\omega_0$. The two terms in Eq.~\eqref{eq:nuBdip} are
then of the same order. Taking the neutrino current at
$\vect R$ from the outset would miss the first term.

As another example, let the two atomic states differ only
in the spin orientation of a single valence electron in an
$s$ orbital. We take a closed-shell core and a spinless
nucleus. A weak static magnetic field may be used to split
the two levels. Here we consider only the coupling to
neutrinos. To lowest order in the electron velocity and in
$|\vect k|a_{\rm at}$, the vector charge contributes only
to $B_0$. The integral of $\vect S_e(\vect x)$ in
Eq.~\eqref{eq:atomicdensities} reduces in the two-level
subspace to the spin $\vect S$ of the valence electron.
Since $\vect J_{\alpha,e}\simeq-2g_A^{e\alpha}\vect S_e$,
Eq.~\eqref{eq:nuq00} gives
\begin{equation*}
 \hat Q_{\alpha,0s,0s'}=
 -2\sqrt2\GF g_A^{e\alpha}\,\vect S\cdot\vect\sigma_{ss'} .
\end{equation*}
Introducing the neutrino spin density at $\vect R$,
\begin{equation*}
 \vect s_{\nu_\alpha}(\vect R)=\frac12\sum_{ss'}
 \vect\sigma_{ss'}\,
 {:}\hat\Phi_{\alpha,0s}^+\hat\Phi_{\alpha,0s'}^-{:},
\end{equation*}
we obtain
\begin{equation}
 \HI^{\nu,(2)}\simeq\sum_\alpha J_\alpha^{\rm ex}
 \vect S\cdot\vect s_{\nu_\alpha}(\vect R),
\label{eq:nuExchange}
\end{equation}
where $J_\alpha^{\rm ex}=-4\sqrt2\GF g_A^{e\alpha}$.
Note that $\vect j_{\nu_\alpha}=-2\vect s_{\nu_\alpha}$
by Eq.~\eqref{eq:nuPhij}. By Eq.~\eqref{eq:flavor}, we have
$J_e^{\rm ex}=-2\sqrt2\GF$ and
$J_\mu^{\rm ex}=J_\tau^{\rm ex}=2\sqrt2\GF$. The difference
in sign is due to the charged current.

In the spinor indices $s$ and $s'$, the coefficient matrix
now reads
\begin{equation}
 \big(\hat Q_{\alpha,0s,0s'}\big)_{ss'}
 =\frac{J_\alpha^{\rm ex}}{2}
 \begin{pmatrix}
 S_z&S_-\\ S_+&-S_z
 \end{pmatrix},
\label{eq:nuKondo}
\end{equation}
where $S_\pm=S_x\pm\ii S_y$. Taking $\ket e$ and $\ket g$
as spin up and down, respectively, we have $S_z=s_z/2$
and $S_\pm=s_\pm$. Equation~\eqref{eq:nuKondo} has the
same form as the exchange matrix in the Kondo
model~\cite{Su2023}. In the present case, the two spinor
components are related through $\zeta_{\vect p}$, and
the interaction also contains pair creation and
annihilation operators. The exchange form alone does not imply a Kondo
effect. For a small Zeeman splitting, one should also
bear in mind that real pair emission is possible only
above the corresponding neutrino mass threshold.

\section{Summary}
\label{sec:summary}

In this work, we have derived the system--environment
Hamiltonian of an atom interacting with radiation and
neutrinos. In QED, the electric-dipole interaction and
the polarization energy arise from the same canonical
transformation. The polarization energy plays the role
of the counterterm in the Caldeira--Leggett model.

Following spontaneous electroweak symmetry breaking, the
exchange of the massive $W$ and $Z$ bosons gives rise at
low energies to a local interaction between the atomic
and neutrino currents. We have expressed this interaction
in terms of products of two fermionic hybrid modes. To
first order in the momentum transfer, the coefficients are
determined by the spatial integral of the atomic current
and its first moments. For an electric dipole transition,
both contribute to the electron vector part of the
transition amplitude. For the two
spin states of a valence electron in the same orbital, the
leading axial coupling has the exchange form of the Kondo
model.

Recently, an exact operator formulation has been developed
for polynomial couplings to Gaussian
environments~\cite{SuWang2026}. A corresponding theory for
fermionic environments is under
development~\cite{FengWangSu}. It would be of interest to
apply the extended dissipaton equation of motion for
quadratic fermionic couplings~\cite{Su2023} to
Eq.~\eqref{eq:nuHybridH} and study the effects of neutrino
scattering and pair emission on atomic coherence.

\begin{acknowledgments}
Support from the National Natural Science Foundation of
China (Nos.\ 224B2305 and 22373091) is gratefully
acknowledged. The authors consulted GPT-6.3 during the preparation of this
manuscript. They have reviewed all AI-assisted content and
take full responsibility for the final manuscript.
\end{acknowledgments}


%

\end{document}